\documentclass[aps,prb,10pt,twocolumn,superscriptaddress,floatfix,longbibliography]{revtex4-2}

\usepackage{graphicx,amsmath,amssymb,epstopdf,wasysym}
\usepackage[space]{grffile}
\usepackage[dvipsnames]{xcolor}
\usepackage{braket,amsfonts}
\usepackage{dsfont}
\usepackage{cancel}
\usepackage[normalem]{ulem}
\usepackage{mathtools}

\usepackage{changes}

\usepackage{hyperref}
    \hypersetup
    { 
        unicode=true, 
        pdftoolbar=true, 
        pdfmenubar=true, 
        pdffitwindow=false, 
        pdfstartview={FitH}, 
        pdfnewwindow=true, 
        colorlinks=true, 
        linkcolor=MidnightBlue, 
        citecolor=Maroon, 
        filecolor=Brown, 
        urlcolor=Maroon 
    }

\newcommand{\up}{\uparrow}
\newcommand{\down}{\downarrow}
\newcommand{\be}{\begin{equation}}
\newcommand{\ee}{\end{equation}}

\newenvironment{eqs}%
{\begin{equation} \begin{aligned}}%
{\end{aligned} \end{equation} }
\newcommand{\beal}{\begin{eqs}}
\newcommand{\eal}{\end{eqs}}

\newcommand{\Rea}{\text{Re }}

\newcommand{\Tr}{\mathrm{Tr}}
\newcommand{\OO}[1]{\mathcal{O}\left(#1\right)}

\newcommand{\CCQ}{Center for Computational Quantum Physics, Flatiron Institute, 162 5th Avenue, New York, NY 10010, USA}
\newcommand{\CCM}{Center for Computational Mathematics, Flatiron Institute, 162 5th Avenue, New York, NY 10010, USA}
\newcommand{\SISSA}{International School for Advanced Studies (SISSA), Via Bonomea 265, I-34136 Trieste, Italy}

\begin{document}

\title{Strengths and limitations of a strong-coupling impurity solver \\ for dynamical mean-field theory}

\author{Ivan Pasqua}
\email{ipasqua@flatironinstitute.org}
\affiliation{\CCQ} 
\affiliation{\SISSA}

\author{Antoine Georges}
\affiliation{\CCQ}
\affiliation{Coll\`ege de France, 11 Place Marcelin Berthelot, 75005 Paris, France}
\affiliation{CPHT, CNRS, \'Ecole Polytechnique, IP Paris, F-91128 Palaiseau, France}
\affiliation{DQMP, University of Geneva, 24 quai Ernest-Ansermet, 1211 Geneva, Switzerland}

\author{Jason Kaye}
\affiliation{\CCQ}
\affiliation{\CCM}

\begin{abstract}
We assess the strengths and limitations of a strong-coupling impurity solver for dynamical mean-field theory, based on a bold hybridization expansion within a pseudoparticle perturbation theory: namely the non-crossing approximation (NCA), the one-crossing approximation (OCA), and its higher-order extensions (XCA). We first show how physical observables, as well as the impurity partition function and free-energy, can be computed directly from the pseudoparticle Green's function output by the impurity solver. 
We then study the convergence of dynamical and thermodynamic quantities up to fifth-order expansions for the single-band Hubbard model across the metal-to-Mott insulator transition. In the Mott insulating phase, convergence is rapid, reaching the accuracy of state-of-the-art continuous-time quantum Monte Carlo solvers at orders of magnitude lower computational cost. In the metallic phase, while the expansion struggles to capture low-temperature Fermi-liquid properties, we find that static quantities converge much more rapidly. Finally, the method provides direct access to the free energy, notoriously difficult to obtain with standard solvers, which we use to locate the first-order Mott transition.
\end{abstract}

\maketitle

\section{Introduction}
Dynamical mean-field theory~\cite{Metzner1989, Georges1992, Georges1996, Kotliar2006} (DMFT) is one of the most widely used frameworks for investigating strongly correlated electron systems. Its success stems from the nonperturbative treatment of local electronic correlations, essential for describing Mott insulators and related phases which often lie beyond the reach of conventional density-functional approximations \cite{Kohn1996, Jones2015}. Within DMFT, the interacting lattice problem is mapped onto an auxiliary impurity model embedded in a self-consistently determined bath, whose solution constitutes the computational bottleneck of the method. Developing accurate and computationally efficient impurity solvers is crucial for extending DMFT predictions to realistic correlated materials. Faster solvers would enable high-throughput calculations across large materials databases, allowing systematic studies of electronic correlations for broad classes of materials. Furthermore, the possibility of generating large datasets at a reduced computational cost paves the way for the development of data-driven approaches to impurity solving \cite{Valenti2026}.

Among the many impurity solvers introduced since the formulation of DMFT, continuous-time quantum Monte Carlo (CT-QMC) methods~\cite{WernerComanac2006,WernerMillis2006,Seth2016,triqs_ctqmc_solver_legendre,parcollet15}, and in particular the continuous-time hybridization expansion (CT-HYB), have become the standard choice for a large class of DMFT applications. Nevertheless, stochastic methods suffer from several practical limitations. Statistical noise limits the accuracy of computed observables, especially at low-temperature and for multiorbital systems, where the off-diagonal elements of the hybridization function may generate a severe sign problem. Moreover, thermodynamic potentials such as the free energy, important for determining the stability of competing phases, are not directly accessible from Monte Carlo sampling, instead requiring computationally expensive and error-prone methods such as thermodynamic integration. These limitations motivate the exploration of complementary deterministic approaches.

We explore a strong-coupling impurity solver based on a pseudoparticle representation of the local many-body states~\cite{Barnes1976, Coleman1984, Eckstein2010}. The method relies on a diagrammatic expansion in the impurity-bath hybridization around the atomic limit, which can be systematically improved by including higher-order contributions. Whereas most previous studies were limited to the computationally inexpensive lowest-order contributions, the non-crossing approximation (NCA)~\cite{Kuramoto1983,Grewe1983,Bickers1987,Eckstein2010} and one-crossing approximation (OCA)~\cite{Pruschke1989, Dai2005,Eckstein2010}, recent algorithmic developments have enabled the direct evaluation of higher-order contributions~\cite{Kaye2024,Huang2025}. The algorithm presented in Ref.~\cite{Huang2025} is implemented in the open-source \texttt{TRIQS/xca} code~\cite{triqs_xca}, and we refer to it as the XCA algorithm. It uses adaptive pole approximations~\cite{Huang2026_adapol} to obtain sum-of-exponentials representations of the imaginary time hybridization function, which are then used to decompose the high-dimensional integrals arising in the diagrammatic expansion; the resulting expressions are then evaluated efficiently using the discrete Lehmann representation (DLR)~\cite{kaye22_dlr,kaye24_cppdlr}. 

The XCA algorithm is deterministic, and therefore free from statistical noise and the fermionic sign problem, offering controllable accuracy at a fixed expansion order $m$. Like CT-HYB, it is straightforwardly parallelizable. Key physical observables such as the free energy can be computed directly, as described in this paper. The scaling with inverse temperature $\beta$ is $\OO{\log^{m+1} \beta}$, more favorable than the $\OO{\beta^3}$ scaling of CT-HYB at moderate expansion orders. The computational cost grows rapidly with $m$ and with the number of orbitals, but $m=5$ for single-orbital calculations and $m=3$ for three-orbital calculations are within reach. We note that alternative deterministic evaluation schemes, based on tensor cross interpolation and quantics tensor train decompositions, have been proposed for the analogous strong coupling expansion in the real-time steady-state formulation, for equilibrium and nonequilibrium problems~\cite{Eckstein2024,KimWerner2025,Geng2025,Kim2026,Schindler2026}.

As a finite-order approximation, the accuracy of XCA and other direct diagram evaluation schemes depends on the convergence of the underlying strong-coupling expansion, which can vary significantly across different physical regimes. Understanding this convergence, together with the associated computational cost, is therefore essential for assessing the practical applicability of the method as a fast, approximate impurity solver. We first provide a self-contained presentation of the pseudoparticle formalism underlying the strong-coupling expansion, with particular emphasis on the evaluation of physical observables and thermodynamic potentials. We then present a systematic comparison of XCA (up to fifth order) with CT-HYB for the single-band Hubbard model on the Bethe lattice, across the paramagnetic metal to Mott insulator transition and down to low temperatures. By examining both dynamical and static quantities, we characterize the convergence of the expansion and identify the regimes in which XCA offers a reliable and computationally efficient alternative to stochastic solvers. We find that convergence is particularly rapid in the Mott insulating regime, where the third-order expansion achieves an accuracy comparable to the statistical uncertainty of CT-HYB at a significantly reduced computational cost. In the metallic regime, convergence is slower and possibly nonmonotonic for low-frequency dynamical quantities, reflecting the known tendency of finite-order strong-coupling expansions to approach a spurious over-screened Kondo-like regime rather than a Fermi liquid~\cite{Kroha2005, Cox1993, Sposetti2016, Parcollet1997, Parcollet1998}. Importantly, we find that static and thermodynamic observables converge substantially faster than dynamical quantities, even in the metallic regime. 

Exploiting the direct access to the free energy and entropy, we investigate the thermodynamics of the Mott transition and the determination of the first-order transition from the free energy balance between coexisting metallic and insulating solutions. We further extend our analysis away from half-filling, examining the evolution of dynamical and thermodynamic properties upon doping. Our results establish the strengths and limitations of XCA within DMFT, highlighting its potential as a fast complementary impurity solver, particularly in regimes for which conventional stochastic methods become computationally demanding or suffer from a severe sign problem.

\section{Strong-coupling expansion of the impurity problem}
\label{sec:strong_coupling}

We consider a multiorbital lattice model of electrons interacting locally, described by a Hamiltonian of the form
\begin{equation}
    H_{\mathrm{latt}} = \sum_{\mathbf{k}} \sum_{ab} H_{ab}(\mathbf{k}) c^\dagger_{a\mathbf{k}} c^{}_{b\mathbf{k}} + \sum_{i} H_{\mathrm{int}}[c^\dagger_{ia},c^{}_{ia}],
\end{equation}
where $c^\dagger_{a\mathbf{k}}$ creates an electron with orbital-spin flavor $a = 1, ..., N$ and wavevector $\mathbf{k}$ in the Brillouin zone, $H_{ab}(\mathbf{k})$ is the one-body part of the Hamiltonian (including the chemical potential), $H_{\mathrm{int}}$ is a local interaction term, and $i$ labels the lattice sites. 

Within DMFT~\cite{Metzner1989,Georges1992,Georges1996}, the self-energy of the lattice problem is replaced by a self-consistently determined local self-energy, this approximation being exact in the limit of infinite lattice coordination,
\begin{equation}
    \mathbf{\Sigma}_\mathrm{latt}(\mathbf{k},i\omega_n) \to \mathbf{\Sigma}_\mathrm{latt}(i\omega_n).
\end{equation}
In the following, a bold symbol ($\mathbf{\Sigma}$) denotes a matrix in orbital-spin space, and $i\omega_n = i(2n+1)\pi T$ a fermionic Matsubara frequency at temperature $T$. The corresponding local lattice Green's function reads
\begin{equation}
\label{eq:G_loc}
\mathbf{G}_{\mathrm{loc}}(i\omega_n)=\frac{1}{N_k}\sum_{\mathbf{k}}\left[i\omega_n \, \mathbf{I}-\mathbf{H}_{\mathbf{k}}-\mathbf{\Sigma}_\mathrm{latt}(i\omega_n)\right]^{-1},
\end{equation}
with $\mathbf{I}$ the identity matrix in orbital-spin space and $N_k$ the number of $\mathbf{k}$-points in the Brillouin zone integral.
The local lattice Green's function and self-energy coincide, at self-consistency, with the ones of an auxiliary Anderson impurity problem (AIM), 
\begin{equation}
    \label{eq:dmft_selfconsistency}
    \mathbf{G}_{\mathrm{imp}}(i\omega_n) = \mathbf{G}_{\mathrm{loc}}(i\omega_n), \quad \mathbf{\Sigma}_{\mathrm{imp}}(i\omega_n) = \mathbf{\Sigma}_\mathrm{latt}(i\omega_n).
\end{equation}
The impurity problem is determined by a local Hamiltonian $H_{\mathrm{loc}}$ containing the local one-body and interaction terms of the original lattice Hamiltonian,
\begin{equation}
    H_{\mathrm{loc}} = \sum_{ab} \varepsilon_{ab} c^\dagger_a c^{}_b + \sum_{abcd} U_{abcd} c^\dagger_a c^\dagger_b c^{}_c c^{}_d,
\end{equation}
where $\varepsilon_{ab}$ is the local part of the one-body Hamiltonian (including the chemical potential), and the second term is the local interaction $H_{\mathrm{int}}$ of the lattice model, written in terms of the interaction tensor $U_{abcd}$. The impurity problem is further specified by a hybridization function $\mathbf{\Delta}(i\omega_n)$ updated self-consistently. The latter must satisfy the Dyson equation
\begin{equation}
    \mathbf{\Delta}(i\omega_n) = i\omega_n \,\mathbf{I} - \boldsymbol{\varepsilon} - \mathbf{\Sigma}_{\mathrm{latt}}(i\omega_n) - \mathbf{G}_{\mathrm{loc}}^{-1}(i\omega_n).
\end{equation}
The impurity model action in imaginary time then reads
\begin{equation}
    \begin{aligned}
    S_{\mathrm{AIM}}
    =& \int_0^\beta d\tau \sum_{a} c^\dagger_a(\tau)\partial_\tau c^{}_a(\tau) + \int_0^\beta d\tau\, H_{\mathrm{loc}}\!\left[c^\dagger_a,c^{}_a\right] \\
    &+ \int_0^\beta d\tau \int_0^\beta d\tau' \sum_{ab} c^\dagger_a(\tau) \Delta_{ab}(\tau-\tau') c^{}_b(\tau').
    \end{aligned}
    \label{eq:impurity_action}
\end{equation}
with $\beta=1/T$ the inverse temperature ($k_B=1$).

The atomic limit corresponds to $\mathbf{\Delta}=\mathbf{0}$: the impurity is decoupled from its bath and the problem reduces to the diagonalization of $H_{\mathrm{loc}}$. A finite hybridization function describes virtual hopping processes between the impurity and the bath, and therefore controls the deviation from the atomic limit. This makes $\mathbf{\Delta}$ a natural parameter for a perturbative expansion in a strong-coupling impurity solver.

Many impurity solvers have been developed to compute $\mathbf{G}_{\mathrm{imp}}$ given $H_{\mathrm{loc}}$ and $\mathbf{\Delta}$, including exact diagonalization~\cite{CaffarelKrauth1994,WeberAmaricci2012}, numerical renormalization group~\cite{Bulla2008,Zitko2009}, and various continuous-time quantum Monte Carlo (CT-QMC) approaches~\cite{WernerComanac2006,WernerMillis2006,Seth2016}. In this work, we discuss a strong-coupling expansion around the atomic limit based on a pseudoparticle representation of the impurity states~\cite{Barnes1976,Coleman1984, Eckstein2010}.

\subsection{Pseudoparticle representation}

We follow the approach of Refs.~\onlinecite{Barnes1976, Coleman1984, Eckstein2010}: in order to treat the hybridization term in the impurity action perturbatively, we enlarge the Hilbert space of the impurity problem so that the hybridization term of the action \eqref{eq:impurity_action} becomes quartic in the new degrees of freedom, and then employ standard perturbation theory. 
The enlarged space will be the auxiliary Fock space of pseudoparticles $\mathcal{H}_{\mathrm{pp}}$. We denote the original impurity Hilbert space by $\mathcal{H}_{\mathrm{imp}}$, and choose a complete many-body basis of this space, denoted $\{\ket{\gamma}\}_{\gamma=1}^{\mathcal{N}}$, where $\mathcal{N}=2^N$. In what follows, operators with a symbol $\hat{\cdot}$ act on the space $\mathcal{H}_{\mathrm{pp}}$, whereas operators without this symbol act on the original impurity Hilbert space $\mathcal{H}_{\mathrm{imp}}$. 

For each basis state $\ket{\gamma}\in\mathcal{H}_{\mathrm{imp}}$, we introduce pseudoparticle creation and annihilation operators $\hat{p}_\gamma^\dagger$ and $\hat{p}^{}_\gamma$ on $\mathcal{H}_{\mathrm{pp}}$. We also introduce a normalized pseudoparticle vacuum state $\ket{\mathrm{vac}}$ such that $\hat{p}^{}_\gamma \ket{\mathrm{vac}}=0$ for all $\gamma$. Finally, we define the pseudoparticle commutation relations given by the following rule: if the state $\ket{\gamma}$ contains an even number of electrons ($n_\gamma$), $\hat{p}^{}_\gamma$ is bosonic, and if $\ket{\gamma}$ contains an odd number of electrons, $\hat{p}^{}_\gamma$ is fermionic. Equivalently,
\begin{equation}
    \begin{aligned}
    \hat{p}^{}_\gamma \hat{p}_\nu^\dagger - \zeta_{\gamma\nu} \hat{p}_\nu^\dagger \hat{p}^{}_\gamma &= \delta_{\gamma\nu},\\
    \hat{p}^{}_\gamma \hat{p}^{}_\nu - \zeta_{\gamma\nu} \hat{p}^{}_\nu \hat{p}^{}_\gamma &= 0,
    \end{aligned}
    \qquad
    \zeta_{\gamma\nu}=(-1)^{n_\gamma n_\nu}.
    \label{eq:pp_statistics}
\end{equation}
The reason for this choice of commutation relations will become clear below.

With these definitions, the pseudoparticle Fock space $\mathcal{H}_{\mathrm{pp}}$ is the closure of the span of all states obtained by acting on the vacuum state $\ket{\mathrm{vac}}$ with products of the pseudoparticle creation operators $\hat{p}_\gamma^\dagger$ , i.e., the states $\ket{\Psi} = \prod_{\gamma=1}^{\mathcal{N}} (\hat{p}_\gamma^\dagger)^{q_\gamma} \ket{\mathrm{vac}}$, with the following constraint: $q_\gamma$ can only be 0 or 1 if $\hat{p}^{}_\gamma$ is fermionic (i.e., if $\ket{\gamma}$ contains an odd number of electrons), while $q_\gamma$ can be any non-negative integer if $\hat{p}^{}_\gamma$ is bosonic (i.e., if $\ket{\gamma}$ contains an even number of electrons).

We associate the impurity many-body states $\ket{\gamma}$ with the single-pseudoparticle states $\ket{\gamma}_{\mathrm{pp}} = \hat{p}_\gamma^\dagger \ket{\mathrm{vac}}$. Thus, the original impurity Hilbert space $\mathcal{H}_{\mathrm{imp}}$ is embedded in the pseudoparticle Fock space $\mathcal{H}_{\mathrm{pp}}$, i.e., the impurity many-body states are the single-pseudoparticle states in $\mathcal{H}_{\mathrm{pp}}$. We refer to the subspace spanned by the orthonormal single-pseudoparticle states $\ket{\gamma}_{\mathrm{pp}}$ as the physical subspace $\mathcal{H}_{\mathrm{phys}}$, and have $\mathcal{H}_{\mathrm{imp}} \cong \mathcal{H}_{\mathrm{phys}} \subset \mathcal{H}_{\mathrm{pp}}$.
Equivalently, defining the pseudoparticle number operator
\begin{equation}
    \hat{Q} \equiv \sum_{\gamma} \hat{p}_\gamma^\dagger \hat{p}^{}_\gamma,
\end{equation}
it can be shown that $\mathcal{H}_{\mathrm{phys}}$ is the $Q=1$ eigenspace of $\hat{Q}$,
\begin{equation} \label{eq:physical_subspace}
    \mathcal{H}_{\mathrm{phys}}
    = \{ \ket{\Psi}\in\mathcal{H}_{\mathrm{pp}} \, | \, \hat{Q}\ket{\Psi}=\ket{\Psi} \}.
\end{equation}
Sectors with $Q=0$ or $Q>1$ are artifacts of the enlarged Hilbert space and must be projected out when computing physical quantities.

We consider the extension of the impurity creation and annihilation operators $c_a^\dagger$ and $c^{}_a$ from $\mathcal{H}_{\mathrm{imp}}$ to operators $\hat{c}_a^\dagger$ and $\hat{c}^{}_a$ on $\mathcal{H}_{\mathrm{pp}}$.
We posit the bilinear representation
\begin{equation}
    \begin{aligned}
        \hat{c}^{}_a &= \sum_{\gamma\nu} F^a_{\gamma\nu} \hat{p}^\dagger_\gamma \hat{p}^{}_\nu, \\
        \hat{c}^\dagger_a &= \sum_{\gamma\nu} (F^a_{\nu\gamma})^* \hat{p}^\dagger_\gamma \hat{p}^{}_\nu,
    \end{aligned}
    \label{eq:bilinear_representation}
\end{equation}
where $F^a_{\gamma\nu} = \bra{\gamma} c^{}_a \ket{\nu}$ are the matrix elements of the original impurity operators. It follows from \eqref{eq:pp_statistics} that
\begin{equation} \label{eq:pp_creation_action}
    \hat{c}^{}_a \ket{\nu}_{\mathrm{pp}}
    = \sum_\gamma F^a_{\gamma\nu} \ket{\gamma}_{\mathrm{pp}},
\end{equation}
and acting from the left with $\bra{\gamma}_{\mathrm{pp}}$ shows that the matrix elements of $\hat{c}^{}_a$ within $\mathcal{H}_{\mathrm{phys}}$ coincide with those of $c^{}_a$ in $\mathcal{H}_{\mathrm{imp}}$. Thus \eqref{eq:bilinear_representation} gives the proper extension of the impurity field operators to $\mathcal{H}_{\mathrm{pp}}$. Further, we show in App.~\ref{app:commutation_relations} that the particular choice of commutation relations \eqref{eq:pp_statistics} ensures that the extended operators $\hat{c}^{}_a$ and $\hat{c}_a^\dagger$ satisfy the canonical anticommutation relations of fermionic operators within $\mathcal{H}_{\mathrm{phys}}$:
\begin{equation}
    \{\hat{c}^{}_a, \hat{c}_b^\dagger\} = \delta_{ab} \hat{Q}, \qquad \{\hat{c}^{}_a, \hat{c}^{}_b\} = \{\hat{c}_a^\dagger, \hat{c}_b^\dagger\} = 0.
\end{equation}

We are now prepared to extend the impurity action in Eq.~\eqref{eq:impurity_action} to the pseudoparticle space $\mathcal{H}_{\mathrm{pp}}$ by replacing the impurity field operators with their extensions \eqref{eq:bilinear_representation}:
\begin{widetext}
    \begin{equation}
        \begin{aligned}
        \hat{S}_{\mathrm{AIM}} = &\int_0^\beta d\tau \sum_{\gamma} \hat{p}_\gamma^\dagger(\tau) \partial_\tau \hat{p}^{}_\gamma(\tau) + \int_0^\beta d\tau \sum_{\gamma\nu} \hat{p}_\gamma^\dagger(\tau) \langle \gamma | H_{\mathrm{loc}} | \nu \rangle \hat{p}^{}_\nu(\tau) \\
        &+ \int_0^\beta d\tau \int_0^\beta d\tau' \sum_{\gamma_1 \gamma_2 \gamma_3 \gamma_4}
        \hat{p}_{\gamma_1}^\dagger(\tau) \hat{p}^{}_{\gamma_2}(\tau) \left( \sum_{ab} (F^a_{\gamma_2\gamma_1} )^* \Delta_{ab}(\tau - \tau')
        F^b_{\gamma_3\gamma_4} \right) \hat{p}_{\gamma_3}^\dagger(\tau') \hat{p}^{}_{\gamma_4}(\tau').
        \end{aligned}
        \label{eq:pp_action}
    \end{equation}
\end{widetext}
The first two terms describe the propagation of atomic many-body states and are quadratic in the pseudoparticle operators. The last term originates from the hybridization function and is quartic in the pseudoparticle operators. This structure makes the atomic limit the natural unperturbed reference point and the hybridization the expansion parameter. The non-crossing approximation (NCA) is the lowest-order approximation in this strong-coupling expansion, retaining the simplest skeleton diagrams for the pseudoparticle self-energy. Systematic corrections are obtained by including diagrams with additional hybridization lines and crossings. The resulting crossing expansion, which we refer to as XCA, has been described in detail in Refs.~\cite{Kaye2024,Huang2025}; here we only summarize the formalism behind the calculation of the impurity observables.

\subsection{Computing physical quantities}
\label{sec:physical_quantities}

A key practical advantage of the XCA formalism over CT-QMC methods is the deterministic computation of both the impurity partition function and the expectation values of physical observables. Indeed, within CT-QMC methods, configurations are sampled with normalized Boltzmann weights, so the partition function itself is never sampled. As a consequence, it is not directly accessible from the Monte Carlo sampling, and quantities such as the free energy and the entropy must be reconstructed indirectly, e.g., through a thermodynamic integration. Expectation values are instead directly accessible, but are obtained from stochastic estimators and therefore subject to statistical uncertainty. In contrast, as we show in the following, within the XCA formalism both the partition function and the physical expectation values can be computed directly, and free of statistical noise, from appropriately weighted traces over the pseudoparticle propagators.

To this end, it is convenient to work in the Hamiltonian formulation of the impurity problem given by the action \eqref{eq:impurity_action}. Assuming a discretized bath, the retarded hybridization function can be represented by coupling the impurity site to a system of non-interacting electrons $f_{\ell}$, leading to the Anderson impurity Hamiltonian
\begin{equation}
    H_{\mathrm{AIM}} =
    H_{\mathrm{loc}}
    + \sum_{a \ell}
    \bigl(
        V_{a \ell} c_a^\dagger f^{}_{\ell} + \mathrm{H.c.}
    \bigr)
    + \sum_{\ell} \epsilon_{\ell} f_{\ell}^\dagger f^{}_{\ell} .
\end{equation}
Here the bath operator $f_{\ell}^\dagger$ creates an electron in the bath state $\ell=1,..., N_b$, with energy $\epsilon_{\ell}$ and coupling constants $V_{a \ell}$ chosen to reproduce the hybridization function of the impurity action, i.e., $\Delta_{ab}(i\omega_n) = \sum_{\ell} V_{a\ell} (i\omega_n - \epsilon_{\ell})^{-1} V_{b\ell}^*$. The Hamiltonian operator $H_{\mathrm{AIM}}$ acts on the Hilbert space $\mathcal{H}_{\mathrm{imp}}\otimes\mathcal{H}_{\mathrm{bath}}$, where $\mathcal{H}_{\mathrm{bath}}$ is the Fock space of the fermionic operators $f_{\ell}$. In the pseudoparticle formulation we replace the impurity operators $c^{}_a$ and $c_a^\dagger$ in the hybridization term of $H_{\mathrm{AIM}}$ by their bilinear representations \eqref{eq:bilinear_representation}, and the local Hamiltonian $H_{\mathrm{loc}}$ by its bilinear pseudoparticle representation $\hat{H}_{\mathrm{loc}} = \sum_{\gamma\nu} \bra{\gamma} H_{\mathrm{loc}} \ket{\nu}\, \hat{p}^\dagger_\gamma \hat{p}^{}_\nu $,
consistent with the second term of Eq.~\eqref{eq:pp_action}. We denote the resulting operator acting on $\mathcal{H}_{\mathrm{pp}}\otimes\mathcal{H}_{\mathrm{bath}}$ by $\hat{H}_{\mathrm{AIM}}$.

Within the pseudoparticle formalism, the expectation value of a physical observable on the impurity site is computed by mapping the corresponding operator to the pseudoparticle space and restricting the traces to the physical subspace. That is, for a pseudoparticle representation $\hat{\mathcal{O}}$ of a physical operator $\mathcal{O}$, we define
\begin{equation}
    \langle \hat{\mathcal{O}} \rangle_{\mathrm{phys}} =
    \frac{ 
        \Tr_\mathrm{phys} \left( e^{-\beta \hat{H}_{\mathrm{AIM}}} \hat{\mathcal{O}} \right)
    }{
        \Tr_\mathrm{phys} \left( e^{-\beta \hat{H}_{\mathrm{AIM}}} \right)
    } ,
    \label{eq:physical_average}
\end{equation}
where
\begin{equation}
    \Tr_\mathrm{phys}( \cdot ) = \sum_{\ket{\psi} \in \mathcal{B}_{\mathrm{phys}} \otimes \mathcal{B}_{\mathrm{bath}}} \bra{\psi} \cdot \ket{\psi}.
\end{equation}
Here, $\mathcal{B}_{\mathrm{phys}}$ and $\mathcal{B}_{\mathrm{bath}}$ denote orthonormal bases of $\mathcal{H}_{\mathrm{phys}}$ and $\mathcal{H}_{\mathrm{bath}}$, respectively. It follows from \eqref{eq:pp_creation_action} that $\langle \hat{\mathcal{O}} \rangle_{\mathrm{phys}} = \langle \mathcal{O} \rangle$. The denominator of Eq.~\eqref{eq:physical_average} is the AIM partition function
\begin{equation}
    Z_{\mathrm{AIM}} = \Tr_{\mathrm{phys}}\left( e^{-\beta\hat{H}_{\mathrm{AIM}}} \right).
    \label{eq:Z_AIM}
\end{equation}

In this subsection, we show that the expectation value \eqref{eq:physical_average} can be computed as
\begin{equation}
    \langle \hat{\mathcal{O}} \rangle_{\mathrm{phys}} = \frac{\sum_{\gamma\nu} \mathcal{O}_{\gamma\nu}\, \mathcal{G}_{\nu\gamma}(\beta)}{\sum_{\gamma} \mathcal{G}_{\gamma\gamma}(\beta)},
    \label{eq:O_phys_from_G}
\end{equation}
where we have introduced the projected pseudoparticle Green's function
\begin{equation}
    \mathcal{G}_{\gamma\nu}(\tau) = -\frac{1}{Z_{\mathrm{bath}}} \Tr_{\mathrm{bath}}\left( e^{-\beta\hat{H}_{\mathrm{AIM}}}\, \hat{p}^{}_\gamma(\tau)\, \hat{p}^\dagger_\nu(0) \right)
    \label{eq:projected_G_main}
\end{equation}
for $0<\tau<\beta$, an $\mathcal{N}\times\mathcal{N}$ matrix written in the many-body basis $\{\ket{\gamma}\}_{\gamma=1}^{\mathcal{N}}$. Here
\begin{equation}
    \Tr_{\mathrm{bath}}( \cdot ) \equiv \sum_{\ket{\psi}\in\{\ket{\mathrm{vac}}\} \otimes\mathcal{B}_{\mathrm{bath}}} \bra{\psi} \cdot \ket{\psi},
    \label{eq:Tr_bath}
\end{equation}
and
\begin{equation}
    \hat{p}^{}_\gamma(\tau) = e^{\tau\hat{H}_{\mathrm{AIM}}}\, \hat{p}^{}_\gamma\, e^{-\tau\hat{H}_{\mathrm{AIM}}}
\end{equation}
are the pseudoparticle operators in the imaginary-time Heisenberg picture. The partition function of the bath alone is given by
\begin{equation}
    Z_{\mathrm{bath}} = \sum_{\ket{\psi}\in\mathcal{B}_{\mathrm{bath}}} \bra{\psi} e^{-\beta\sum_{\ell} \epsilon_{\ell} f_{\ell}^\dagger f^{}_{\ell}} \ket{\psi}.
    \label{eq:Z_bath}
\end{equation}
While deriving Eq.~\eqref{eq:O_phys_from_G}, we will also show that the AIM partition function \eqref{eq:Z_AIM} can be computed as
\begin{equation}
    Z_{\mathrm{AIM}} = -Z_{\mathrm{bath}} \sum_{\gamma} \mathcal{G}_{\gamma\gamma}(\beta).
    \label{eq:Z_AIM_from_G}
\end{equation}
The projected pseudoparticle Green's function \eqref{eq:projected_G_main} is the main output of strong-coupling solvers (see Sec.~\ref{sec:projected_G_computation}), so Eqs.~\eqref{eq:O_phys_from_G} and \eqref{eq:Z_AIM_from_G} are the central results of this subsection.

In App. \ref{app:projected_G}, we show that Eqs.~\eqref{eq:O_phys_from_G} and \eqref{eq:Z_AIM_from_G} can be straightforwardly proven once the definition~\eqref{eq:projected_G_main} is in hand. However, it is illuminating to show how the projected pseudoparticle Green's function emerges naturally from the pseudoparticle formalism. We therefore derive these relations from this perspective, using the same grand-canonical formulation on which the diagrammatic expansion of strong-coupling solvers is built. We will see that this expansion can be restricted to its leading order in the pseudoparticle fugacity, which is determined by the projected pseudoparticle Green's function.

Whereas \eqref{eq:physical_average} and \eqref{eq:Z_AIM} are traces restricted to the physical subspace, i.e., to the $Q=1$ eigenspace of $\hat{Q}$~\eqref{eq:physical_subspace}, the pseudoparticle theory and the hybridization expansion are formulated on the pseudoparticle Fock space. To implement projection onto the physical subspace, we work in the grand-canonical ensemble of pseudoparticles~\cite{Barnes1976,Coleman1984,Eckstein2010} by introducing a Lagrange multiplier $\lambda$ conjugate to $\hat{Q}$.

The derivation then proceeds in three steps. We first introduce the grand-canonical partition function and decompose it into sectors of fixed pseudoparticle number, identifying the bath and the AIM partition functions as the coefficients of its two lowest orders in the fugacity. We then express the AIM partition function and the physical expectation values~\eqref{eq:physical_average} as $\lambda\to\infty$ limits of grand-canonical expectation values. Finally, we evaluate these grand-canonical expectation values in terms of the grand-canonical pseudoparticle Green's function, and show that, in the $\lambda\to\infty$ limit, only the projected pseudoparticle Green's function~\eqref{eq:projected_G_main} remains.

\textit{Grand-canonical ensemble and fixed-$Q$ sectors.}
We define the grand-canonical partition function as
\begin{equation}
    \begin{aligned}
    Z_G(\lambda) &= \Tr \left( e^{-\beta(\hat{H}_{\mathrm{AIM}}+\lambda\hat{Q})} \right) \\
    &= \sum_{\ket{\psi}\in\mathcal{B}_{\mathrm{pp}}\otimes\mathcal{B}_{\mathrm{bath}}} \bra{\psi} e^{-\beta(\hat{H}_{\mathrm{AIM}}+\lambda\hat{Q})}  \ket{\psi},
    \end{aligned}
    \label{eq:Z_G}
\end{equation}
where $\mathcal{B}_{\mathrm{pp}}$ denotes an orthonormal basis of $\mathcal{H}_{\mathrm{pp}}$. We define the canonical partition function restricted to the sector with pseudoparticle number $Q$ as
\begin{equation}
    Z_C(Q) = \Tr_Q \left( e^{-\beta\hat{H}_{\mathrm{AIM}}} \right) \equiv \sum_{\ket{\psi} \in \mathcal{B}_Q} \bra{\psi} e^{-\beta\hat{H}_{\mathrm{AIM}}} \ket{\psi},
    \label{eq:Tr_Q}
\end{equation}
where $\mathcal{B}_Q$ denotes an orthonormal basis of the $Q$ eigenspace of $\hat{Q}$ in $\mathcal{H}_{\mathrm{pp}}\otimes\mathcal{H}_{\mathrm{bath}}$, with $\hat{Q}$ acting on the pseudoparticle factor.
Since every term of $\hat{H}_{\mathrm{AIM}}$ involving the impurity is bilinear in the pseudoparticle operators, with one creation and one annihilation operator, $\hat{Q}$ is a conserved quantity, i.e., $[\hat{H}_{\mathrm{AIM}}, \hat{Q}] = 0$. We can therefore decompose the trace in Eq.~\eqref{eq:Z_G} into sectors of fixed pseudoparticle number, giving a relation between $Z_G$ and $Z_C$:
\begin{equation}
    \begin{aligned}
    Z_G(\lambda) &= \sum_{Q=0}^{\infty} e^{-\beta\lambda Q} \Tr_Q \left( e^{-\beta\hat{H}_{\mathrm{AIM}}} \right)\\
    & = \sum_{Q=0}^{\infty} \xi^Q Z_C(Q).
    \label{eq:Z_G_decomposition_in_Q}
    \end{aligned}
\end{equation}
Here we have defined the fugacity $\xi\equiv e^{-\beta\lambda}$ associated with the pseudoparticle number.

In the limit $\lambda\to\infty$, i.e., $\xi\to 0$, the sum is dominated by the sectors with the lowest pseudoparticle number, so we compute the first two coefficients, $Z_C(0)$ and $Z_C(1)$.
The $Q=0$ sector is $\ket{\mathrm{vac}}\otimes\mathcal{H}_{\mathrm{bath}}$, with basis $\mathcal{B}_{Q=0}=\{\ket{\mathrm{vac}}\}\otimes\mathcal{B}_{\mathrm{bath}}$, so $\Tr_{Q=0}$ coincides with $\Tr_{\mathrm{bath}}$ in Eq.~\eqref{eq:Tr_bath}. For any $\ket{\psi} \in \mathcal{B}_{Q=0}$, it follows from Eq.~\eqref{eq:bilinear_representation} that $\hat{c}^{}_a \ket{\psi} = \hat{c}_a^\dagger\ket{\psi} = \hat{H}_{\mathrm{loc}}\ket{\psi} = 0$. Since the bath operators $f_{\ell}$ and $f_{\ell}^\dagger$ anticommute with $\hat{c}^{}_a$ and $\hat{c}_a^\dagger$, only the bath term of $\hat{H}_{\mathrm{AIM}}$ survives when acting on $\ket{\psi} \in \mathcal{B}_{Q=0}$, and we have
\begin{equation}
    \begin{aligned}
    Z_C(0)
    &= \sum_{\ket{\psi}\in\mathcal{B}_{Q=0}} \bra{\psi} e^{-\beta\sum_{\ell} \epsilon_{\ell} f_{\ell}^\dagger f^{}_{\ell}} \ket{\psi} = Z_\mathrm{bath},
    \end{aligned}
    \label{eq:Z_C0}
\end{equation}
where in the last step we used that the bath operators act as the identity on the pseudoparticle vacuum, and recalled Eq.~\eqref{eq:Z_bath}.
Similarly, since $\mathcal{B}_{Q=1}=\mathcal{B}_{\mathrm{phys}}\otimes\mathcal{B}_{\mathrm{bath}}$, $\Tr_{Q=1}$ coincides with $\Tr_{\mathrm{phys}}$, and $Z_C(1)$ is the AIM partition function~\eqref{eq:Z_AIM}:
\begin{equation}
    Z_C(1) = \Tr_{\mathrm{phys}}\left( e^{-\beta \hat{H}_\mathrm{AIM}} \right) = Z_{\mathrm{AIM}}.
\end{equation}
It then follows from Eqn.~\eqref{eq:Z_G_decomposition_in_Q} that
\begin{equation}
    Z_G(\lambda) = Z_{\mathrm{bath}} + \xi\, Z_{\mathrm{AIM}} + O(\xi^2).
    \label{eq:Z_G_expansion}
\end{equation}

\textit{Physical quantities as $\lambda\to\infty$ limit.}
The physical term of order $\xi$ in Eq.~\eqref{eq:Z_G_expansion}, as well as the numerator of Eq.~\eqref{eq:physical_average}, can be isolated by considering grand-canonical expectation values of operators multiplied by $\hat{Q}$, since $\hat{Q}$ weights each fixed-$Q$ sector by its pseudoparticle number, eliminating the $Q=0$ contribution. We show this first for $Z_{\mathrm{AIM}}$, and then for the numerator of Eq.~\eqref{eq:physical_average}.

We denote the expectation value of an operator $\hat{A}$ in the grand-canonical ensemble by
\begin{equation}
    \langle \hat{A} \rangle_\lambda = \frac{1}{Z_G(\lambda)} \Tr\left( e^{-\beta(\hat{H}_{\mathrm{AIM}}+\lambda\hat{Q})}\, \hat{A} \right),
    \label{eq:GC_average}
\end{equation}
so that
\begin{equation}
    \begin{aligned}
    \langle \hat{Q}\rangle_{\lambda}
    &= \frac{1}{Z_G(\lambda)}\Tr\left(\hat{Q}e^{-\beta(\hat{H}_{\mathrm{AIM}}+\lambda\hat{Q})}\right) \\
    &= \frac{1}{Z_G(\lambda)}\sum_{Q=1}^{\infty} Z_C(Q)\,Q\,\xi^{Q}.
    \end{aligned}
\end{equation}
Therefore
\begin{equation}
    \begin{aligned}
    \xi^{-1}\langle \hat{Q}\rangle_{\lambda}Z_G(\lambda)
    &= \sum_{Q=1}^{\infty} Q\,Z_C(Q)\,\xi^{Q-1} \\
    &= Z_C(1) + O(\xi)\,.
    \end{aligned}
    \label{eq:Z_AIM_from_Q}
\end{equation}
Taking the limit $\lambda\to\infty$ ($\xi \to 0$) of Eqs.~\eqref{eq:Z_G_decomposition_in_Q} and \eqref{eq:Z_AIM_from_Q} yields
\begin{equation}
    \begin{aligned}
    \lim_{\lambda\to\infty} Z_G(\lambda) &= Z_\mathrm{bath}, \\
    \lim_{\lambda\to\infty} \xi^{-1}\langle \hat{Q}\rangle_{\lambda}Z_G(\lambda) &= Z_{\mathrm{AIM}},
    \end{aligned}
\end{equation}
so that
\begin{equation}
    Z_{\mathrm{AIM}} = Z_\mathrm{bath}\lim_{\lambda\to\infty} \xi^{-1}\langle \hat{Q}\rangle_{\lambda}.
    \label{eq:Z_AIM_from_Q_limit}
\end{equation}
Having expressed the denominator of Eq.~\eqref{eq:physical_average} as a $\lambda\to\infty$ limit, we now consider its numerator.
Recalling that $\Tr_{Q=1}=\Tr_{\mathrm{phys}}$, the expectation value~\eqref{eq:physical_average} of an operator $\hat{\mathcal{O}} = \sum_{\gamma\nu} \mathcal{O}_{\gamma\nu}\, \hat{p}^\dagger_\gamma \hat{p}^{}_\nu$ reads
\begin{equation}
    \langle \hat{\mathcal{O}} \rangle_\mathrm{phys} = \frac{ \Tr_{Q=1}\left( e^{-\beta \hat{H}_{\mathrm{AIM}}} \hat{\mathcal{O}}\right) }{Z_{\mathrm{AIM}}}.
    \label{eq:physical_average_Q1}
\end{equation}
We have
\begin{equation}
    \begin{aligned}
    \langle \hat{\mathcal{O}} \hat{Q} \rangle_{\lambda} &= \frac{1}{Z_G(\lambda)}\sum_{Q=0}^{\infty} \Tr_Q\left( e^{-\beta \hat{H}_{\mathrm{AIM}}} \hat{\mathcal{O}}  \right) Q \, \xi^{Q} \\
    & =  \frac{\xi}{Z_\mathrm{bath}}\Tr_{Q=1}\left(e^{-\beta \hat{H}_{\mathrm{AIM}}}\hat{\mathcal{O}}\right) + O(\xi^2) \, ,
    \end{aligned}
\end{equation}
where in the second line we used that $Z_G(\lambda)=Z_{\mathrm{bath}}+O(\xi)$.
Therefore
\begin{equation}
    \lim_{\lambda\to\infty}\left(\langle \hat{\mathcal{O}}\hat{Q}\rangle_{\lambda}\,Z_\mathrm{bath}\,\xi^{-1}\right)
    = \Tr_{Q=1}\left( e^{-\beta\hat{H}_{\mathrm{AIM}}} \hat{\mathcal{O}} \right).
    \label{eq:OQ_limit}
\end{equation}
Inserting Eqs.~\eqref{eq:Z_AIM_from_Q_limit} and \eqref{eq:OQ_limit} into Eq.~\eqref{eq:physical_average_Q1}, we obtain
\begin{equation} \label{eq:O_phys_from_Q_limit}
    \langle \hat{\mathcal{O}}\rangle_\mathrm{phys}  = \lim_{\lambda \to \infty} \frac{\langle \hat{\mathcal{O}}\hat{Q}\rangle_{\lambda}}{\langle \hat{Q}\rangle_{\lambda}} .
\end{equation}
This expression can be simplified further by decomposing $\langle \hat{\mathcal{O}}\rangle_{\lambda}$ into $Q$ sectors:
\begin{equation}
    \begin{aligned}
    \langle \hat{\mathcal{O}} \rangle_{\lambda} &= \frac{1}{Z_G(\lambda)}\sum_{Q=0}^{\infty} \Tr_Q\left( e^{-\beta \hat{H}_{\mathrm{AIM}}} \hat{\mathcal{O}}  \right) \xi^{Q} \\
    & =  \frac{\xi}{Z_\mathrm{bath}}\Tr_{Q=1}\left(e^{-\beta \hat{H}_{\mathrm{AIM}}}\hat{\mathcal{O}}\right) + O(\xi^2) \, .
    \end{aligned}
\end{equation}
The $Q=0$ term vanishes, $\Tr_{Q=0}(e^{-\beta \hat{H}_{\mathrm{AIM}}}\hat{\mathcal{O}})=0$, because each term of $\hat{\mathcal{O}}$ contains an annihilation operator $\hat{p}_\nu$ that annihilates every state for which the pseudoparticle factor is the vacuum state. Hence $\langle \hat{\mathcal{O}}\rangle_{\lambda}$ and $\langle \hat{\mathcal{O}}\hat{Q}\rangle_{\lambda}$ agree to leading order in $\xi$. More precisely,
\begin{equation}
    \begin{aligned}
    \langle \hat{\mathcal{O}}\hat{Q}\rangle_{\lambda} - \langle \hat{\mathcal{O}}\rangle_{\lambda} &= \frac{1}{Z_G(\lambda)}\sum_{Q=2}^{\infty} (Q-1)\,\Tr_Q\left( e^{-\beta \hat{H}_{\mathrm{AIM}}} \hat{\mathcal{O}}  \right) \xi^{Q} \\
    &= O(\xi^2) \, .
    \end{aligned}
\end{equation}
According to Eq.~\eqref{eq:Z_AIM_from_Q}, $\langle \hat{Q}\rangle_{\lambda} = \xi\, Z_{\mathrm{AIM}}/Z_{\mathrm{bath}} + O(\xi^2)$, so
\begin{equation}
    \frac{\langle \hat{\mathcal{O}}\hat{Q}\rangle_{\lambda} - \langle \hat{\mathcal{O}}\rangle_{\lambda}}{\langle \hat{Q}\rangle_{\lambda}} = O(\xi) \xrightarrow[\lambda\to\infty]{} 0 \, .
\end{equation}
Therefore \eqref{eq:O_phys_from_Q_limit} can be replaced by
\begin{equation}
    \langle \hat{\mathcal{O}}\rangle_{\mathrm{phys}}  = \lim_{\lambda \to \infty} \frac{\langle \hat{\mathcal{O}}\rangle_{\lambda}}{\langle \hat{Q}\rangle_{\lambda}}.
    \label{eq:O_phys_lambda}
\end{equation}

\textit{Connection to the pseudoparticle Green's function.}
Since both $\hat{\mathcal{O}}$ and $\hat{Q}$ are bilinear in the pseudoparticle operators, their expectation values are naturally expressed in terms of the single-pseudoparticle Green's function. The single-pseudoparticle Green's function is defined in the grand-canonical ensemble as
\begin{equation}
    \begin{aligned}
    \mathcal{G}^{\lambda}_{\gamma\nu}(\tau) &= -\langle T_{\tau}\{\, \hat{p}_\gamma^{\lambda}(\tau)\, \hat{p}_\nu^{\lambda \, \dagger}(0)\} \rangle_{\lambda} \\
    &= - \frac{1}{Z_G(\lambda)} \Tr \left( e^{-\beta(\hat{H}_{\mathrm{AIM}}+\lambda \hat{Q})} \, T_{\tau}\{ \, \hat{p}_\gamma^{\lambda}(\tau)\, \hat{p}_\nu^{\lambda \, \dagger}(0)\} \right),
    \end{aligned}
    \label{eq:G_lambda}
\end{equation}
where $T_\tau\{ \cdot\}$ is the imaginary-time-ordering operator and $\hat{p}_\gamma^{\lambda}(\tau)$ are the time-evolved pseudoparticle operators
\begin{equation}
    \hat{p}^\lambda_\gamma(\tau)=e^{\tau(\hat{H}_{\mathrm{AIM}}+\lambda \hat{Q})} \, \hat{p}^{}_\gamma \, e^{-\tau(\hat{H}_{\mathrm{AIM}}+\lambda \hat{Q})}.
\end{equation}
The diagrammatic expansion in the hybridization is naturally formulated in terms of this Green's function on the pseudoparticle Fock space. We have
\begin{equation}
    \begin{multlined}
    -\sum_{\gamma\nu} \mathcal{O}_{\gamma\nu}\, \mathcal{G}^{\lambda}_{\nu\gamma}(\beta) \\ = \frac{1}{Z_G(\lambda)} \Tr\left( e^{-\beta(\hat{H}_{\mathrm{AIM}}+\lambda \hat{Q})} \sum_{\gamma\nu} \mathcal{O}_{\gamma\nu}\, \hat{p}_\gamma^\dagger \hat{p}^{}_\nu \right)
    = \langle \hat{\mathcal{O}} \rangle_\lambda,
    \end{multlined}
    \label{eq:O_lambda_from_G}
\end{equation}
where we have used the cyclic property of the trace.
In particular, for $\hat{\mathcal{O}}=\hat{Q}$, $\mathcal{O}_{\gamma\nu}=\delta_{\gamma\nu}$ and $\langle \hat{Q} \rangle_\lambda = -\sum_\gamma \mathcal{G}^{\lambda}_{\gamma\gamma}(\beta)$.

To extract the leading order in $\xi$ of Eq.~\eqref{eq:O_lambda_from_G}, we need to make the $\lambda$ dependence of $\mathcal{G}^{\lambda}(\tau)$ explicit. This dependence enters \eqref{eq:G_lambda} both through the Boltzmann weight and the time evolution of the pseudoparticle operators. To handle the time evolution, we note that
\begin{equation}
    \hat{p}^\lambda_\gamma(\tau) = e^{\tau \lambda \hat{Q} } \, \hat{p}^{}_\gamma(\tau) \, e^{-\tau \lambda \hat{Q}},
\end{equation}
so that
\begin{equation}
    \partial_{\lambda}\hat{p}^\lambda_\gamma(\tau)
    = e^{\tau \lambda \hat{Q}} \, [\tau \hat{Q},\hat{p}^{}_\gamma(\tau)] \, e^{-\tau \lambda \hat{Q} }
    = -\tau \, \hat{p}^\lambda_\gamma(\tau)
\end{equation}
and
\begin{equation}
    \hat{p}_\gamma^{\lambda}(\tau)=e^{-\lambda\tau}\hat{p}^{}_\gamma(\tau).
\end{equation}
For the Boltzmann weight, we decompose the trace into fixed-$Q$ sectors:
\begin{widetext}
\begin{equation}
    \begin{aligned}
        \mathcal{G}^{\lambda}_{\gamma\nu}(\tau)
        &= -\frac{e^{-\lambda \tau}}{Z_G(\lambda)} \sum_{Q=0}^{\infty} \xi^{Q}\, \Tr_Q\left( e^{-\beta \hat{H}_{\mathrm{AIM}}}\, T_\tau\{ \hat{p}^{}_\gamma(\tau)\, \hat{p}_\nu^\dagger(0) \} \right) \\
        &= e^{-\lambda \tau} \left[ -\frac{1}{Z_\mathrm{bath}}  \Tr_{Q=0}\left( e^{-\beta \hat{H}_{\mathrm{AIM}}}\, T_\tau\{ \hat{p}^{}_\gamma(\tau)\, \hat{p}_\nu^\dagger(0) \} \right) + O(\xi) \right].
    \end{aligned}
\end{equation}
\end{widetext}
The time-ordering can be neglected in the $Q=0$ trace. Indeed, for $\tau<0$ the time-ordered product is $\zeta_{\gamma\nu}\,\hat{p}^\dagger_\nu(0)\,\hat{p}^{}_\gamma(\tau)$, with $\zeta_{\gamma\nu}$ the statistical sign defined in Eq.~\eqref{eq:pp_statistics}, and its $Q=0$ trace vanishes since $e^{-\tau\hat{H}_{\mathrm{AIM}}}$ leaves the $Q=0$ sector invariant and $\hat{p}^{}_\gamma$ annihilates it. The leading term is therefore nonzero only for $0<\tau<\beta$, where $T_\tau$ can be removed. Since moreover $\Tr_{Q=0}=\Tr_{\mathrm{bath}}$, the leading term is precisely the projected pseudoparticle Green's function~\eqref{eq:projected_G_main}, which is therefore related to the grand-canonical one by
\begin{equation}
    \mathcal{G}^{\lambda}_{\gamma\nu}(\tau) = e^{-\lambda \tau} \left[ \mathcal{G}_{\gamma\nu}(\tau) + O(\xi) \right] , \qquad 0<\tau<\beta .
    \label{eq:G_lambda_vs_projected}
\end{equation}
The projected Green's function is independent of $\lambda$, and is the leading term in the fugacity expansion of the grand-canonical pseudoparticle Green's function. This is how the projected pseudoparticle propagator emerges in the theory: the hybridization expansion, formulated for $\mathcal{G}^{\lambda}$ on the whole pseudoparticle Fock space, can be restricted to its leading order in $\xi$, which is entirely determined by $\mathcal{G}$. Since the latter is nonzero only for $0<\tau<\beta$, the diagrammatic expansion can be carried out entirely in terms of this retarded propagator, as done in XCA~\cite{Kaye2024,Huang2025}. Evaluating Eq.~\eqref{eq:G_lambda_vs_projected} at $\tau=\beta$ and inserting it into Eq.~\eqref{eq:O_lambda_from_G}, we obtain
\begin{equation}
    \langle \hat{\mathcal{O}} \rangle_\lambda = -\xi \sum_{\gamma\nu} \mathcal{O}_{\gamma\nu}\, \mathcal{G}_{\nu\gamma}(\beta) + O(\xi^2),
\end{equation}
and in particular
\begin{equation}
    \langle \hat{Q} \rangle_\lambda = -\xi \sum_{\gamma} \mathcal{G}_{\gamma\gamma}(\beta) + O(\xi^2).
\end{equation}
Inserting these expressions into Eqs.~\eqref{eq:O_phys_lambda} and \eqref{eq:Z_AIM_from_Q_limit} yields Eqs.~\eqref{eq:O_phys_from_G} and \eqref{eq:Z_AIM_from_G}, respectively.

\subsection{Computing the projected pseudoparticle Green's function}
\label{sec:projected_G_computation}
In the absence of a bath hybridization, i.e., in the atomic limit, the projected pseudoparticle Green's function satisfies the equation of motion
\begin{equation}
    (-\partial_\tau - H_\mathrm{loc}) \, \mathcal{G}^0(\tau) = 0 \, , \quad \mathcal{G}^0(0) = - \mathbb{I},
    \label{EOF_gg0}
\end{equation}
where $\mathbb{I}$ is the $\mathcal{N}\times\mathcal{N}$ identity matrix. When the hybridization is included, $\mathcal{G}(\tau)$ satisfies
\begin{equation}
    (-\partial_\tau - H_\mathrm{loc} - \mathcal{S} *) \, \mathcal{G}(\tau) = 0 \, , \quad \mathcal{G}(0) = - \mathbb{I} \, ,
    \label{EOF_gg}
\end{equation}
where $\mathcal{S}(\tau)$ is the pseudoparticle self-energy, and
\begin{equation}
    (\mathcal{S} * \mathcal{G}) (\tau) = \int_0^\tau d\tau' \mathcal{S}(\tau -\tau') \, \mathcal{G}(\tau') \, .
\end{equation}
The self-energy is computed by means of standard diagrammatic perturbation theory in the hybridization function $\mathbf{\Delta}$, truncated at a given order~\cite{Kaye2024,Huang2025}. Similarly, the physical single-particle Green's function of the impurity, $G_{ab}(\tau) \equiv -\langle T_\tau\{ c^{}_a(\tau)\, c_b^\dagger(0) \} \rangle$, is obtained from the projected pseudoparticle Green's function through a diagrammatic expansion in $\mathbf{\Delta}$, truncated at an order consistent with that of the pseudoparticle self-energy. This perturbation theory is naturally formulated for the pseudoparticle Green's function defined on the pseudoparticle Fock space $\mathcal{H}_{\mathrm{pp}}$, from which \eqref{eq:projected_G_main} is obtained by projecting onto the physical subspace~\cite{Eckstein2010}, as shown by Eq.~\eqref{eq:G_lambda_vs_projected}. The projected pseudoparticle Green's function, as well as the single-particle Green's function of the impurity, are outputs of strong coupling hybridization expansion solvers~\cite{Eckstein2010,Kaye2024,Huang2025} such as the XCA solver~\cite{Kaye2024,Huang2025}.

\subsection{Computing the free energy}
The impurity free energy $f_\mathrm{imp}$ is defined through the partition function of the impurity site, obtained by tracing out the bath degrees of freedom from the AIM partition function, i.e., by dividing $Z_\mathrm{AIM}$ by the bath partition function~\eqref{eq:Z_bath}. Using Eq.~\eqref{eq:Z_AIM_from_G}, we then find
\begin{equation}
        e^{-\beta f_\mathrm{imp}} = \frac{Z_\mathrm{AIM}}{Z_\mathrm{bath}} = - \sum_\gamma \mathcal{G}_{\gamma\gamma}(\beta).
\end{equation}
In practice, a further point must be taken into account. To improve numerical stability, strong coupling solvers including XCA, solve the equations of motion~\eqref{EOF_gg0} and \eqref{EOF_gg} in the presence of energy shifts, which must be removed when extracting $f_\mathrm{imp}$. In the atomic limit, the shifted projected Green's function $\tilde{\mathcal{G}}^0(\tau)$ satisfies
\begin{equation}
    (-\partial_\tau - H_\mathrm{loc} - \eta_0) \, \tilde{\mathcal{G}}^0(\tau) = 0 \, , \quad \tilde{\mathcal{G}}^0(0) = - \mathbb{I},
\end{equation}
and is therefore related to the unshifted one by
\begin{equation}
    \tilde{\mathcal{G}}^0(\tau) = e^{-\eta_0 \tau} \, \mathcal{G}^0(\tau).
\end{equation}
The shift $\eta_0$ is chosen so as to normalize the shifted atomic partition function,
\begin{equation}
    e^{-\beta \tilde{f}_\mathrm{imp}^0} = - \sum_\gamma \tilde{\mathcal{G}}^0_{\gamma\gamma}(\beta) = 1
\end{equation}
which, since $\mathcal{G}^0(\beta) = -e^{-\beta H_\mathrm{loc}}$ from Eq.~\eqref{EOF_gg0}, fixes it in terms of the local Hamiltonian as
\begin{equation}
    \eta_0 = \frac{1}{\beta} \ln \left( \mathrm{Tr} \, e^{-\beta H_\mathrm{loc}} \right).
\end{equation}
Similarly, the equation of motion~\eqref{EOF_gg} for the interacting projected pseudoparticle Green's function is replaced by
\begin{equation}
    (-\partial_\tau - H_\mathrm{loc} - (\eta_0 + \eta) - \mathcal{S} *) \, \tilde{\mathcal{G}}(\tau) = 0 \, , \quad \tilde{\mathcal{G}}(0) = - \mathbb{I} \, ,
\end{equation}
where $\eta$ is an additional shift which normalizes the shifted partition function of the interacting impurity site. The shifted and unshifted projected Green's functions are related by
\begin{equation}
    \tilde{\mathcal{G}}(\tau) = e^{-(\eta_0 + \eta) \tau} \, \mathcal{G}(\tau),
\end{equation}
so that the shifted impurity free energy is given by
\begin{equation}
    \begin{aligned}
        e^{-\beta \tilde{f}_\mathrm{imp}} & = - \sum_\gamma \tilde{\mathcal{G}}_{\gamma\gamma}(\beta) \\
        & = e^{-\beta(\eta_0 + \eta)} \, e^{-\beta f_\mathrm{imp}} = 1.
    \end{aligned}
\end{equation}
Therefore, the physical impurity free energy is simply given by the total energy shift,
\begin{equation}
    f_\mathrm{imp} = - ( \eta_0 + \eta ).
\end{equation}
Here $\eta$ is determined self-consistently during the solution of the equations of motion and is provided as output by the XCA solver; more details on how it is determined can be found in Appendix~C of Ref.~\cite{Huang2025}.

Once $f_\mathrm{imp}$ is known, the lattice free energy per site can be obtained from the Luttinger-Ward functional $\Phi[G, U]$~\cite{Georges1996}, i.e., the functional of the Green's function and the interaction parameters which encodes the many-body effects of the system. Since, within DMFT, the Luttinger-Ward functional of the lattice (per site) coincides with that of the impurity problem, the lattice free energy per site can be expressed in terms of the impurity free energy as~\cite{Kotliar2006} 
\begin{equation}
    \begin{aligned}
    f_\mathrm{latt} &= f_{\mathrm{imp}}
    - T \sum_{n} \mathrm{Tr} \biggl[ \ln \mathbf{G}_{\mathrm{loc}}(i\omega_n) + \\
    &\quad + \frac{1}{N_k}\sum_{\mathbf{k}} \ln\!\left( i\omega_n \mathbf{I} - \mathbf{H}_{\mathbf{k}} - \mathbf{\Sigma}_\mathrm{latt}(i\omega_n) \right) \biggr] ,
    \end{aligned}
    \label{f_latt}
\end{equation}
where the trace runs over the orbital-spin indices. In the single-band case considered in the following, the one-body Hamiltonian is diagonal in spin space, $H_{\sigma\sigma'}(\mathbf{k}) = (\epsilon_{\mathbf{k}} - \mu)\,\delta_{\sigma\sigma'}$, as are the local self-energy $\Sigma_\sigma(i\omega_n)$ and Green's function $G_{\mathrm{loc},\sigma}(i\omega_n)$. The sum over $\mathbf{k}$ can then be replaced by an integral over the non-interacting density of states $D_0(\epsilon) = N_k^{-1} \sum_{\mathbf{k}} \delta(\epsilon - \epsilon_{\mathbf{k}})$, and Eq.~\eqref{f_latt} reduces to~\cite{Georges1996}
\begin{equation}
    \begin{aligned}
    f_\mathrm{latt} &= f_{\mathrm{imp}}
    - T \sum_{n\sigma} \biggl[ \ln G_{\mathrm{loc},\sigma}(i\omega_n) +\\
    &\quad + \int\! d\epsilon\, D_0(\epsilon) \ln\!\left( i\omega_n + \mu - \epsilon - \Sigma_\sigma(i\omega_n) \right) \biggr] .
    \end{aligned}
    \label{f_latt_single_band}
\end{equation}
For the semicircular density of states of the Bethe lattice
\begin{equation}
    D_0(\epsilon) = \frac{2}{\pi D^2}\sqrt{D^2-\epsilon^2}, \qquad |\epsilon|\le D,
    \label{eq:DOS_Bethe}
\end{equation}
considered later, the energy integral in Eq.~\eqref{f_latt_single_band} can be evaluated analytically (see App.~\ref{app:f_latt_Bethe}) giving
\begin{equation}
    f_\mathrm{latt} = f_{\mathrm{imp}} - \frac{D^2}{8}\, T \sum_{n\sigma} G_{\mathrm{loc},\sigma}^2(i\omega_n).
    \label{f_latt_Bethe}
\end{equation}

\section{Single-band Hubbard model on the Bethe lattice}
We investigate the strengths and limitations of the XCA algorithm within the DMFT approximation for the single-band Hubbard model on the Bethe lattice, a prototypical example of a strongly correlated electron system. We focus on the low-temperature regime, where the system undergoes a metal-to-Mott insulator (MI) transition in absence of magnetic order. The Hubbard model is defined by the Hamiltonian
\begin{equation}
    H = -\frac{t}{\sqrt{Z}} \sum_{\langle ij\rangle\sigma} c_{i\sigma}^\dagger c^{}_{j\sigma}
    + U \sum_i n_{i\up} n_{i\down}
    - \mu \sum_{i\sigma} n_{i\sigma},
\end{equation}
with $t/\sqrt{Z}$ the hopping amplitude between nearest-neighbor sites $i$ and $j$, $Z$ the coordination number of the Bethe lattice, taken in the limit $Z\to\infty$ where DMFT becomes exact~\cite{Georges1996}, $U$ the local repulsion strength, $\mu$ the chemical potential, $c^\dagger_{i \sigma}$ the creation operator for an electron with spin $\sigma$ at site $i$, and $n_{i\sigma} = c_{i\sigma}^\dagger c^{}_{i\sigma}$ the corresponding number operator. For the Bethe lattice, we use the semicircular noninteracting density of states of Eq.~\eqref{eq:DOS_Bethe}. We fix the half-bandwidth $D=2t=2$ throughout. 

All calculations use the \texttt{TRIQS/xca} library \cite{Kaye2024,Huang2025,kaye24_cppdlr,kaye22_dlr}, which is part of the \texttt{TRIQS} project \cite{parcollet15}.
Within the XCA algorithm, imaginary time quantities are represented using the discrete Lehmann representation (DLR) \cite{kaye22_dlr,kaye24_cppdlr}, and we fix the error tolerance $\epsilon_\mathrm{DLR}=10^{-6}$ and frequency cutoff $\omega^\mathrm{max}_\mathrm{DLR}=10$. Each DMFT calculation involves two nested self-consistency loops: for a given hybridization function, the pseudoparticle Dyson equation is solved self-consistently within the impurity solver (see Refs.~\cite{Kaye2024,Huang2025}), and the hybridization function is in turn updated in the outer DMFT loop. We converge the pseudoparticle and DMFT self-consistency loops to tolerances $\epsilon_\mathrm{pp}=10^{-5}$ and $\epsilon_\mathrm{DMFT}=10^{-4}$, respectively, defined as the maximum absolute change between successive iterations of the pseudoparticle Green's function and of the hybridization function $\Delta(\tau)$ on the DLR imaginary-time nodes. The hybridization function is fitted with poles using the \texttt{adapol} library~\cite{Huang2026_adapol}, with tolerance $\epsilon_\mathrm{adapol}=10\,\epsilon_\mathrm{DLR}$.

To assess convergence with respect to the strong coupling expansion order $m$, we obtain a DMFT reference solution using the TRIQS implementation~\cite{Seth2016} of the continuous-time hybridization expansion (CT-HYB) impurity solver~\cite{Gull2011,WernerComanac2006,WernerMillis2006,triqs_ctqmc_gull,triqs_ctqmc_solver_legendre,lewin_thesis}. We estimate the statistical accuracy of the reference solution by solving the same impurity problem ten times independently on the converged DMFT hybridization bath and computing the standard deviation of desired quantities (self-energy in Matsubara frequency and static observables), which, divided by the mean, gives the relative error on the reference solution shown in the figures.
\begin{figure}[tbp]
    \centering
    \includegraphics[width=0.48\textwidth]{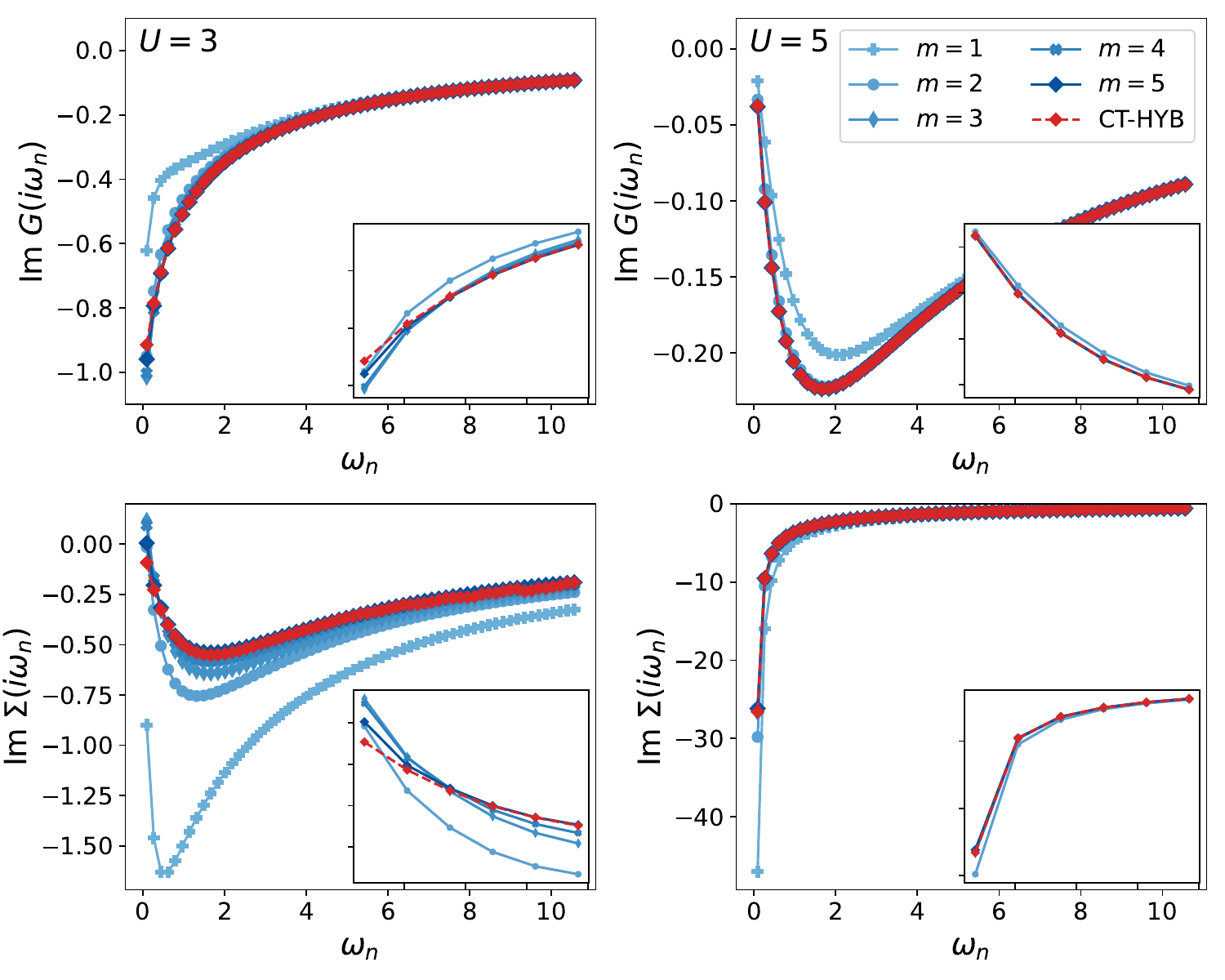}
    \caption{Matsubara Green's function $G(i\omega_n)$ and self-energy $\Sigma(i\omega_n)$ for the metallic ($U=3$) and Mott insulating ($U=5$) regimes of the half-filled Hubbard model at $\beta = 36$, for different expansion orders $m$, as well as the CT-HYB reference solution. $\Rea G(i \omega_n)$ and $\Rea \Sigma(i \omega_n)$ are zero by particle-hole symmetry. Insets show the first $6$ positive Matsubara frequencies. Error bars of the CT-HYB data are smaller than the symbol size and therefore not visible.}
    \label{fig:G_Sigma_iw}
\end{figure}
\begin{figure}[tbp]
    \centering
    \includegraphics[width=0.48\textwidth]{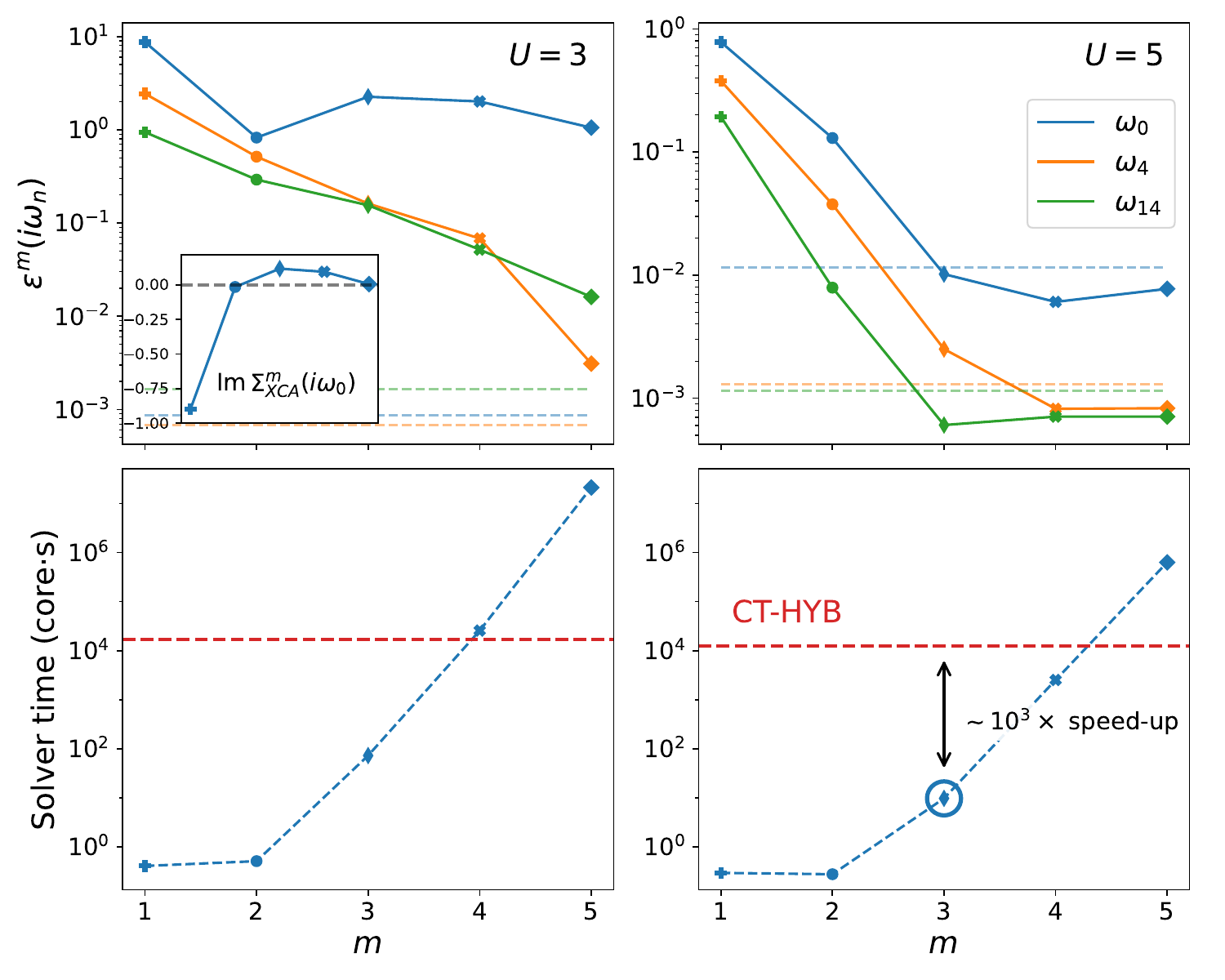}
    \caption{(Top) Relative error $\varepsilon^m(i\omega_n) \equiv |(\Sigma_{\mathrm{XCA}}^{m}(i\omega_n)-\Sigma_{\mathrm{CT-HYB}}(i\omega_n))/\Sigma_{\mathrm{CT-HYB}}(i\omega_n)|$ of the self-energy with respect to the CT-HYB reference solution for the metallic ($U=3$) and Mott insulating ($U=5$) regimes of the half-filled Hubbard model at $\beta = 36$. Horizontal dashed lines indicate the estimated relative error on the CT-HYB reference solution, computed as the standard deviation over ten independent runs. The inset shows the imaginary part of the self-energy at $i \omega_0$, which develops a non-physical positive value in the metallic regime, improving non-monotonically with the expansion order. (Bottom) Average solver time (summed over all cores) for a single impurity solution within a DMFT iteration versus expansion order $m$.}
    \label{fig:Convergence_iwn}
\end{figure}
\begin{figure*}[tp]
    \centering
    \begin{minipage}{0.8\textwidth}
        \centering
        \includegraphics[width=\textwidth]{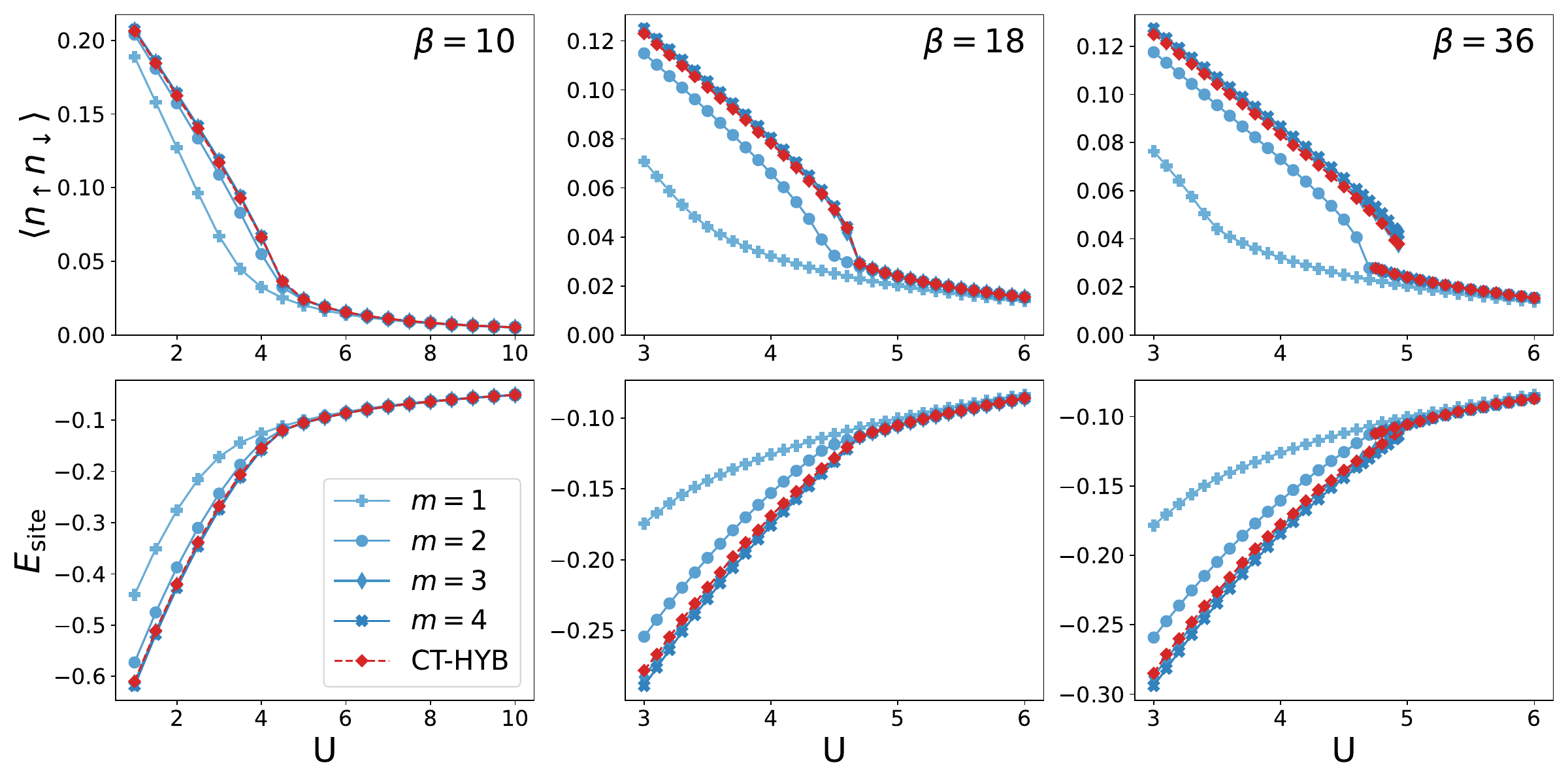}
        \caption{Double occupancy $\langle n_{\up} n_{\down} \rangle$ and total energy per site $E_\mathrm{site}$ across the metallic to Mott insulating crossover ($\beta=10$), critical point ($\beta=18$), and first-order transition ($\beta=36$). A third-order expansion already gives good agreement with the reference solution, even in the metallic regime, but convergence is faster in the insulating phase.}
        \label{fig:docc_Esite_halffilling}
    \end{minipage}
\end{figure*}
\subsection{Dynamical Green's function}
We start by examining the dynamical properties of the half-filled system, i.e., one electron per site on average. In Fig.~\ref{fig:G_Sigma_iw} we show the Matsubara Green's function and self-energy, i.e., the local lattice quantities $G_{\mathrm{loc}}(i\omega_n)$ and $\Sigma_{\mathrm{latt}}(i\omega_n)$ of Eqs.~\eqref{eq:G_loc} and~\eqref{eq:dmft_selfconsistency}, for increasing expansion order $m$, at two representative values of the interaction strength $U$: one corresponding to a metallic solution ($U=3$) and one corresponding to an insulating solution ($U=5$). Since the solution is paramagnetic, we drop the spin index, and for brevity we omit subscripts, writing simply $G(i\omega_n)$ and $\Sigma(i\omega_n)$. We compute the CT-HYB reference solution using $N_{\mathrm{cycles}} = 10^7$ Monte Carlo cycles. We set the inverse temperature to $\beta=36$, corresponding to $T \approx T_c/2$, with $T_c$ the temperature of the critical endpoint of the metal-MI transition line~\cite{RozenbergChitraKotliar1999,BullaCostiVollhardt2001}.

XCA captures both the metallic and the insulating solutions, but the convergence with the expansion order is markedly faster in the insulating case. This is expected: as discussed in Sec.~\ref{sec:strong_coupling}, XCA is a systematic expansion in the hybridization around the atomic limit and the Mott insulating solution is adiabatically connected to this limit. The Mott gap suppresses low-energy charge fluctuations between the impurity and the bath, so the atomic states remain a good starting point and a few orders are enough to capture the corrections. The top-right panel of Fig.~\ref{fig:Convergence_iwn} shows the relative error of the self-energy in the insulating case at three representative Matsubara frequencies, $i \omega_0$, $i \omega_4$, and $i \omega_{14}$. The error decreases rapidly and at a similar rate at all three frequencies, and at third order it is already roughly at the level of the estimated statistical uncertainty of the CT-HYB reference. 

In the metallic regime, by contrast, the low-energy physics is controlled by coherent quasiparticles, which emerge from many coherent hybridization processes. A truncated strong-coupling expansion captures these processes only approximately, and convergence is therefore slower. The issue is particularly severe at low Matsubara frequencies, as shown in the top-left panel of Fig.~\ref{fig:Convergence_iwn}. This is due to a known flaw of the strong-coupling expansion underlying the XCA algorithm. Within NCA, i.e., the first-order expansion, as well as in its higher-order extensions, which retain only a finite number of skeleton diagrams for the pseudoparticle self-energy, the low-energy physics is driven toward an over-screened Kondo-like regime, and the correct Fermi-liquid limit is not recovered~\cite{Kroha2005, Cox1993, Sposetti2016, Parcollet1997, Parcollet1998, Goldberger2026}. At low temperatures, this deficiency can lead to a non-monotonic convergence with expansion order of the self-energy at the lowest frequencies. In extreme cases, the XCA self-energy can display an unphysical finite positive imaginary part at low positive frequencies (see inset of the top-left panel of Fig.~\ref{fig:Convergence_iwn}). 

The bottom panels of Fig.~\ref{fig:Convergence_iwn} show the total solver time required for a single impurity solution within a DMFT iteration. These are averaged over the DMFT iterations, with each order initialized from the converged solution at the previous order. The timings are larger in the metallic regime, where the initial guess is further from convergence and the pseudoparticle self-consistency requires more iterations. At first and second order (NCA and OCA), the solver time is approximately the same, since it is dominated by the pole fit of the hybridization function with \texttt{adapol}. The CT-HYB reference solution requires a few hours, comparable to the fourth-order XCA expansion. In the insulating regime, however, the third-order expansion already reaches an accuracy comparable to the statistical uncertainty of CT-HYB in approximately 10 seconds, i.e., roughly three orders of magnitude faster. This illustrates the main appeal of XCA as a fast solver for insulating systems. Furthermore, given the mild cost scaling with temperature of XCA compared to CT-HYB, this advantage is expected to grow at lower temperatures. In the metallic regime, where higher expansion orders are needed, the gain is nullified by the rapid growth in cost with the expansion order $m$. The cost of the diagram evaluation can be further reduced by exploiting the symmetries of the impurity problem~\cite{Rilloranza_inprep}.

\begin{figure}[t]
    \centering
    \includegraphics[width=0.48\textwidth]{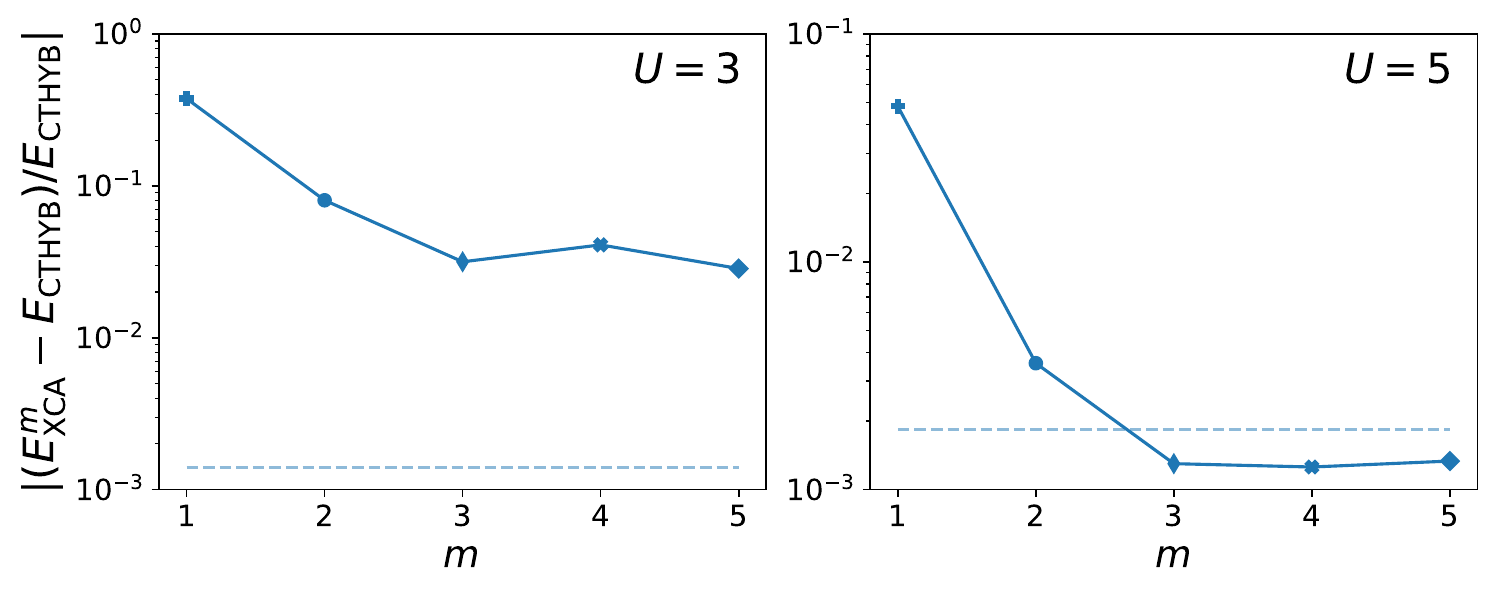}
    \caption{Relative difference of the energy per site with respect to the reference solution for a metallic ($U=3$) and insulating ($U=5$) solution at $\beta = 36$. Horizontal dashed lines indicate the estimated relative accuracy of the CT-HYB reference solution, computed as the standard deviation over ten independent runs.}
    \label{fig:Convergence_energy}
\end{figure}
\subsection{Static and thermodynamic quantities}
\label{sec:static_thermo}
We next consider the static and thermodynamic quantities characterizing the metallic and insulating regimes in the half-filled system. As we show below, these quantities converge substantially faster with the expansion order than the dynamical ones, including in the metallic regime. This can be understood from the structure of the expansion: static observables are obtained directly from the pseudoparticle propagators, computed at a given order in the hybridization, whereas the single-particle Green's function requires a further diagrammatic expansion on top of these propagators~\cite{Kaye2024}, which compounds the truncation error. As a result, XCA captures the thermodynamics of the metallic phase considerably better than its low-energy Fermi-liquid properties. 
\begin{figure}[t]
    \centering
    \includegraphics[width=0.48\textwidth]{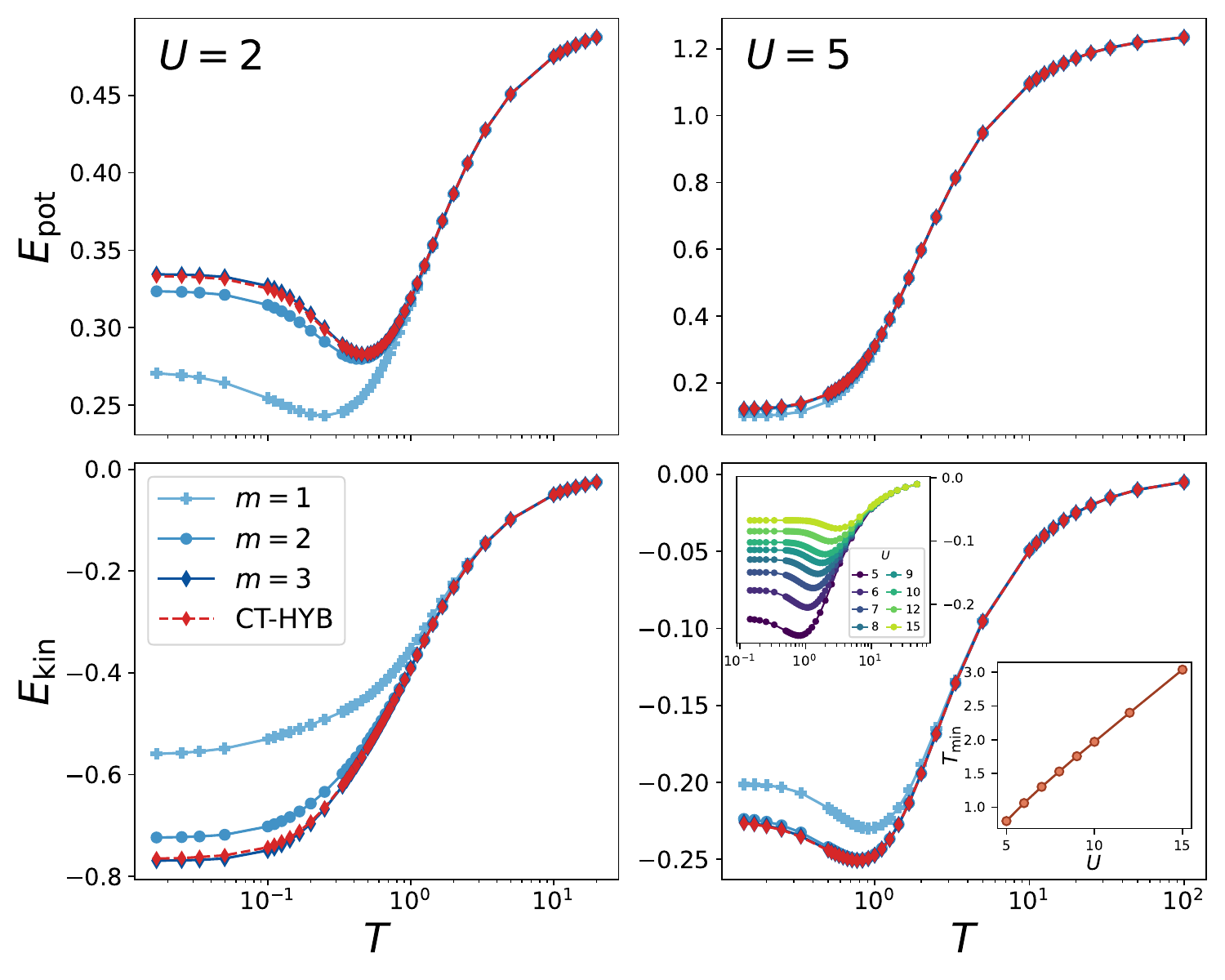}
    \caption{Potential and kinetic energy per site as a function of temperature for the metallic ($U=3$) and insulating ($U=5$) solutions. The minimum in the potential energy of the metallic solution is a signature of the Pomeranchuk effect, while the minimum in the kinetic energy of the insulating solution originates from the thermal activation of particle-hole excitations across the Mott gap. Top-left inset: kinetic energy for several values of $U$, showing how the minimum shifts. Bottom-right inset: temperature of the minimum, $T_{\min}$, as a function of $U$, displaying a linear dependence.}
    \label{fig:Epot_Ekin_convergence}
\end{figure}
\begin{figure*}[tbp]
    \centering
    \begin{minipage}{0.8\textwidth}
        \centering
        \includegraphics[width=\textwidth]{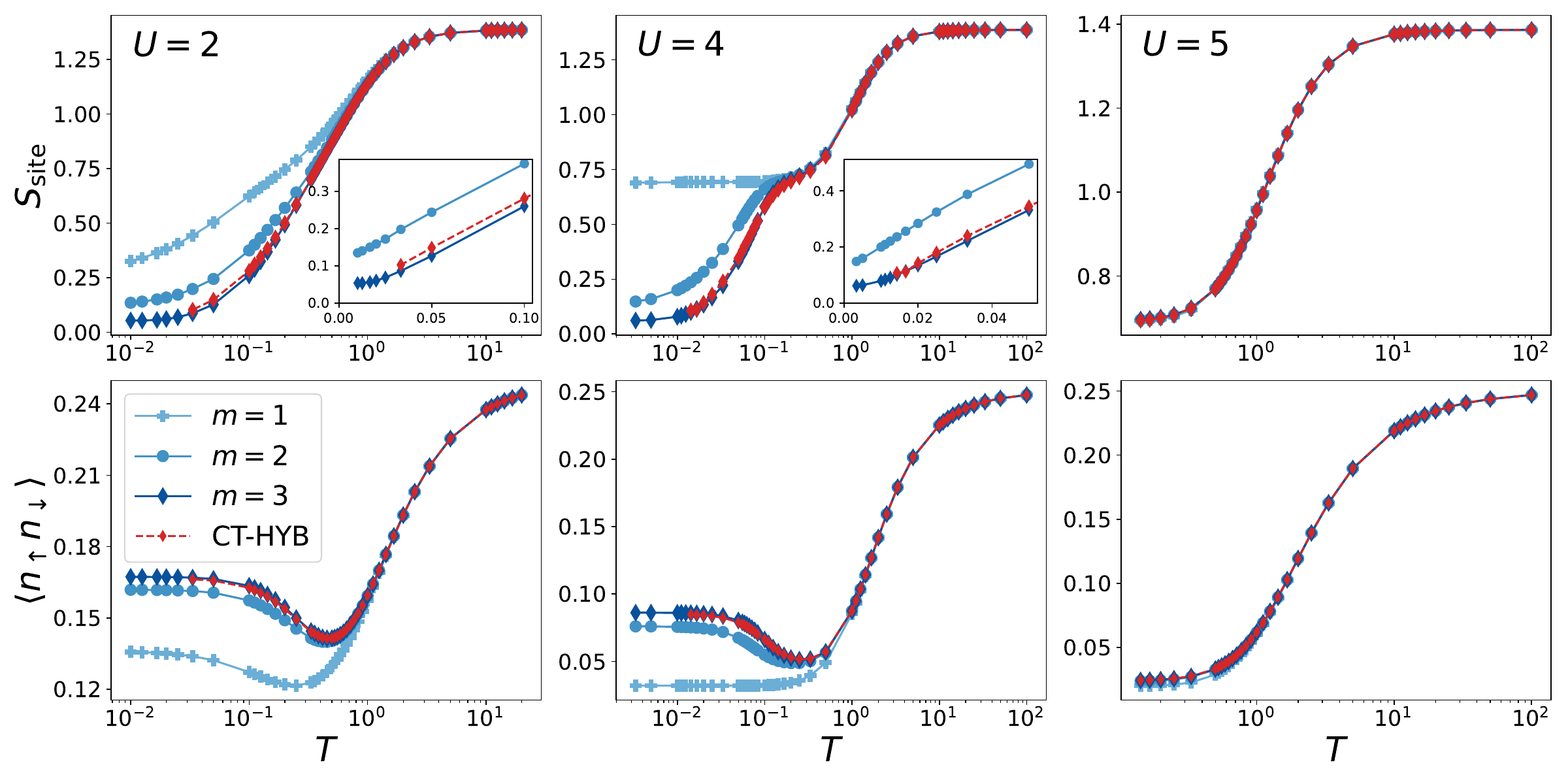}
        \caption{Entropy (first row) and double occupancy (second row) as a function of temperature for the weakly correlated metal ($U=2$), strongly correlated metal ($U=4$), and Mott insulator ($U=5$). The insets show the low-temperature entropy of the metallic solutions on a linear temperature scale, where the finite-order expansion deviates from the linear in $T$ Fermi-liquid behavior. In the Mott insulator, the entropy saturates to $\ln 2$ at low temperature. The minimum of the double occupancy in the metallic regime is a signature of the Pomeranchuk effect.}
        \label{fig:Entropy&Pomeranchuk}
    \end{minipage}
\end{figure*}

In Fig.~\ref{fig:docc_Esite_halffilling}, we show the expectation value of the double occupancy $\langle n_{\up} n_{\down} \rangle$ and the total energy per site $E_{\mathrm{site}}$ across the metal to Mott insulator crossover ($\beta = 10$), the critical point ($\beta = 18$), and the first-order transition ($\beta = 36$). The double occupancy provides a measure of the local charge fluctuations, which are strongly suppressed in the Mott insulating phase. On the other hand, the energy per site is a thermodynamic quantity which also includes the contribution from the kinetic energy. 

Both quantities show a smooth crossover from metallic to insulating behavior as $U$ increases at $\beta=10$, which sharpens as the temperature is lowered toward the critical point. Below the critical temperature, the double occupancy and energy per site jump discontinuously at the first-order transition, with a coexistence region in which both metallic and insulating solutions can be stabilized. To access both solutions in the coexistence region, we perform two sweeps in $U$. Starting from the metallic phase at small $U$, we increase $U$ and initialize each DMFT calculation with the converged solution at the previous value, thereby following the metallic branch into the coexistence region. Conversely, starting from the Mott insulator at large $U$ and decreasing $U$, we follow the insulating branch. The XCA method is able to capture the overall trends of these quantities across the crossover, critical point, and first-order transition, even in the metallic regime. In the metallic regime, the low-order expansions overestimate the interaction effects, leading to a bias toward the insulating solution, while third-order expansion already gives good agreement with the reference solution. 

In Fig.~\ref{fig:Convergence_energy}, we show the convergence of the energy per site with the expansion order for the metallic ($U=3$) and insulating ($U=5$) cases at $\beta = 36$. Once again, in the insulating case, the third order expansion is already within the accuracy of the reference solution. In the metallic case, the convergence is slower, but the relative difference with respect to the reference solution is better than that for the frequency-dependent self-energy. We note that the potential and kinetic energies converge with errors of opposite signs, as can be seen in Fig.~\ref{fig:Epot_Ekin_convergence}, leading to a more accurate total energy. This is not a coincidence: lower expansion orders are biased towards a more correlated solution, which has a lower potential energy and a higher kinetic energy. 

The potential and kinetic energies display non-monotonic behavior with varying temperature in the metallic and insulating solutions, respectively. The minimum in the potential energy of the metallic solution is a signature of the Pomeranchuk effect, which we discuss in more detail below. The minimum in the kinetic energy of the insulating solution is a consequence of the decrease in kinetic energy as particle-hole excitations are thermally activated in the Mott insulating phase, a signature of the crossover from a localized to a more itinerant regime at finite temperature. To corroborate this interpretation, the insets of Fig.~\ref{fig:Epot_Ekin_convergence} show the evolution of the location of the minimum as a function of the interaction strength $U$. The minimum depends linearly on $U$ and thus on the Mott gap, which is the relevant energy scale for thermal activation of particle-hole excitations in the Mott insulating phase.

\subsubsection*{Entropy, Pomeranchuk effect, and lattice free energy}
A key advantage of the XCA algorithm is that it gives direct access to the impurity free energy and, through it, the lattice free energy, as discussed in Sec.~\ref{sec:physical_quantities}. The free energy and entropy are fundamental thermodynamic quantities, not easily accessible with Monte Carlo-based impurity solvers. Within XCA, both the free energy and the energy per site come from a single calculation at the desired temperature, so the entropy at a given temperature follows directly from $S = \beta (E - F)$. Monte Carlo solvers instead require a thermodynamic integration of the energy per site: one starts from a reference point at which the entropy is known, e.g.\ the infinite-temperature limit $S = \ln 4$ of the half-filled Hubbard model, and integrates the thermodynamic relation $T\,\partial S/\partial T = \partial E/\partial T$ down to the desired temperature
\begin{equation}
    S(T) = S(T_{\mathrm{ref}}) + \int_{T_{\mathrm{ref}}}^{T} \frac{1}{T'} \frac{\partial E}{\partial T'} dT'. 
\end{equation}
Performing the integration in the inverse temperature $\beta$ is preferable numerically:
\begin{equation}
    S(\beta) = S(\beta_{\mathrm{ref}}) + \left[\beta' E(\beta')\right]_{\beta_{\mathrm{ref}}}^{\beta} - \int_{\beta_{\mathrm{ref}}}^{\beta} E(\beta')\,d\beta'.
\end{equation} 
We emphasize that this procedure is not only computationally expensive, as it requires multiple calculations at different temperatures, but also prone to numerical errors, as it involves a numerical integration of the energy per site, which can be noisy due to statistical sampling error. Moreover, the choice of the reference point and the integration path affect the final result.

In Fig.~\ref{fig:Entropy&Pomeranchuk}, we show the entropy as a function of temperature for values of $U$ corresponding to the weakly correlated metal ($U=2$), strongly correlated metal ($U=4$), and Mott insulator ($U=5$).
In the metallic regime, the entropy decreases as temperature is lowered, as expected for a Fermi liquid. However, a finite order expansion does not capture the correct low-temperature behavior of the metallic solution, and the entropy does not approach zero at zero temperature, as it should for a Fermi liquid. From the insets of the upper left and middle panels of Fig.~\ref{fig:Entropy&Pomeranchuk}, we see that the entropy deviates at low temperature from the linear-in-$T$ behavior expected for a Fermi liquid. We observe a finite intercept at zero temperature, a signature of the spurious over-screened Kondo-like regime into which the NCA approximation and its finite-order extensions flow at low temperature~\cite{Kroha2005, Cox1993, Sposetti2016, Parcollet1997, Parcollet1998}. Increasing the expansion order improves the accuracy of the entropy, and pushes the deviation from the Fermi liquid regime to lower temperatures. On the other hand, in the Mott insulating regime, the entropy correctly saturates at low temperature to a finite value $S=\ln(2)$, a signature of the localized magnetic moments of the non-magnetic DMFT solution. Surprisingly, the entropy in the Mott insulating regime is already well-reproduced at first order. We attribute this to the fact that, although the kinetic and potential energies are separately inaccurate at low expansion order, their biases largely compensate one another, yielding an accurate total energy and entropy per site.

\begin{figure}[t]
    \centering
    \includegraphics[width=0.48\textwidth]{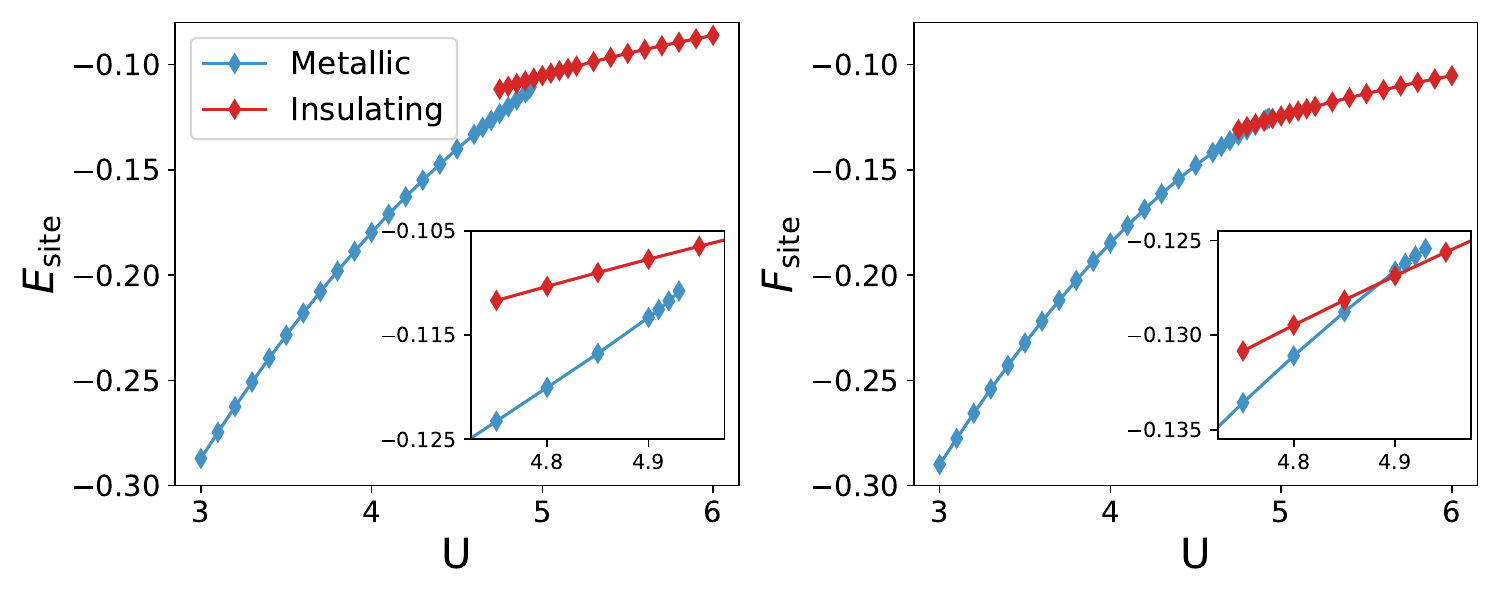}
    \caption{Total energy and free energy per site across the first-order transition at $\beta=36$. Although the metallic solution has a lower energy than the insulating one throughout the coexistence region, their free energies cross at $U \approx 4.9$, giving the location of the first-order transition. Results are obtained with a third-order expansion, which is converged for these quantities (see text).}
    \label{fig:first_order_Esite_Fsite}
\end{figure}
An interesting entropic phenomenon captured by the DMFT metallic solution of the Hubbard model is the Pomeranchuk effect, which manifests as a non-monotonic temperature dependence of the double occupancy (see second row of Fig.~\ref{fig:Entropy&Pomeranchuk}). Upon cooling from high temperature, the double occupancy decreases as local charge fluctuations are progressively suppressed, particularly in the metallic regime close to the Mott transition. At low temperature, however, the metallic solution displays the opposite trend: the double occupancy initially decreases upon heating from $T=0$, signaling a crossover toward a more localized state driven by the entropic stabilization of local moments. The XCA solver reproduces this effect at every expansion order, with the location of the double-occupancy minimum becoming more accurate with increasing order---a third-order expansion is already in good agreement with the reference solution. As expected, the minimum shifts to lower temperatures with increasing $U$, reflecting the reduction of the Kondo temperature as the Mott transition is approached. In the Mott insulating regime, by contrast, the double occupancy remains small at low temperature and shows no Pomeranchuk effect, since local moments are already formed. 

We conclude this subsection by considering the energy and free energy per site across the first-order transition at $\beta=36$, shown in Fig.~\ref{fig:first_order_Esite_Fsite}. In the coexistence region, the energy per site of the metallic solution is always lower than that of the insulating one. Thus, looking only at the energy per site, one would naively conclude that the metallic solution is always thermodynamically favored. However, the relevant thermodynamic potential is the free energy, whose minimization determines the location of the first-order transition. Since at low temperature the metallic solution has a lower entropy than the insulating one, it is natural to expect that, within part of the coexistence region, the insulating phase may acquire a lower free energy despite its higher internal energy. In this regime, the system is therefore expected to be insulating even though a metastable metallic solution can still be stabilized. This scenario is indeed confirmed by Fig.~\ref{fig:first_order_Esite_Fsite}, in which the free energies of the metallic and insulating solutions cross at $U \approx 4.9$, thereby identifying the location of the first-order transition. These results were obtained using a third-order expansion, which is sufficiently converged for the free energy: at this order, both the energy per site across the transition (Fig.~\ref{fig:docc_Esite_halffilling}) and the low-temperature entropy (Fig.~\ref{fig:Entropy&Pomeranchuk}) agree well with the CT-HYB reference, and hence so does the free energy $F = E - TS$. This analysis underscores the importance of accessing the free energy in order to accurately determine the location of the finite-temperature thermodynamic transition.
\begin{figure}[t]
    \centering
    \includegraphics[width=0.48\textwidth]{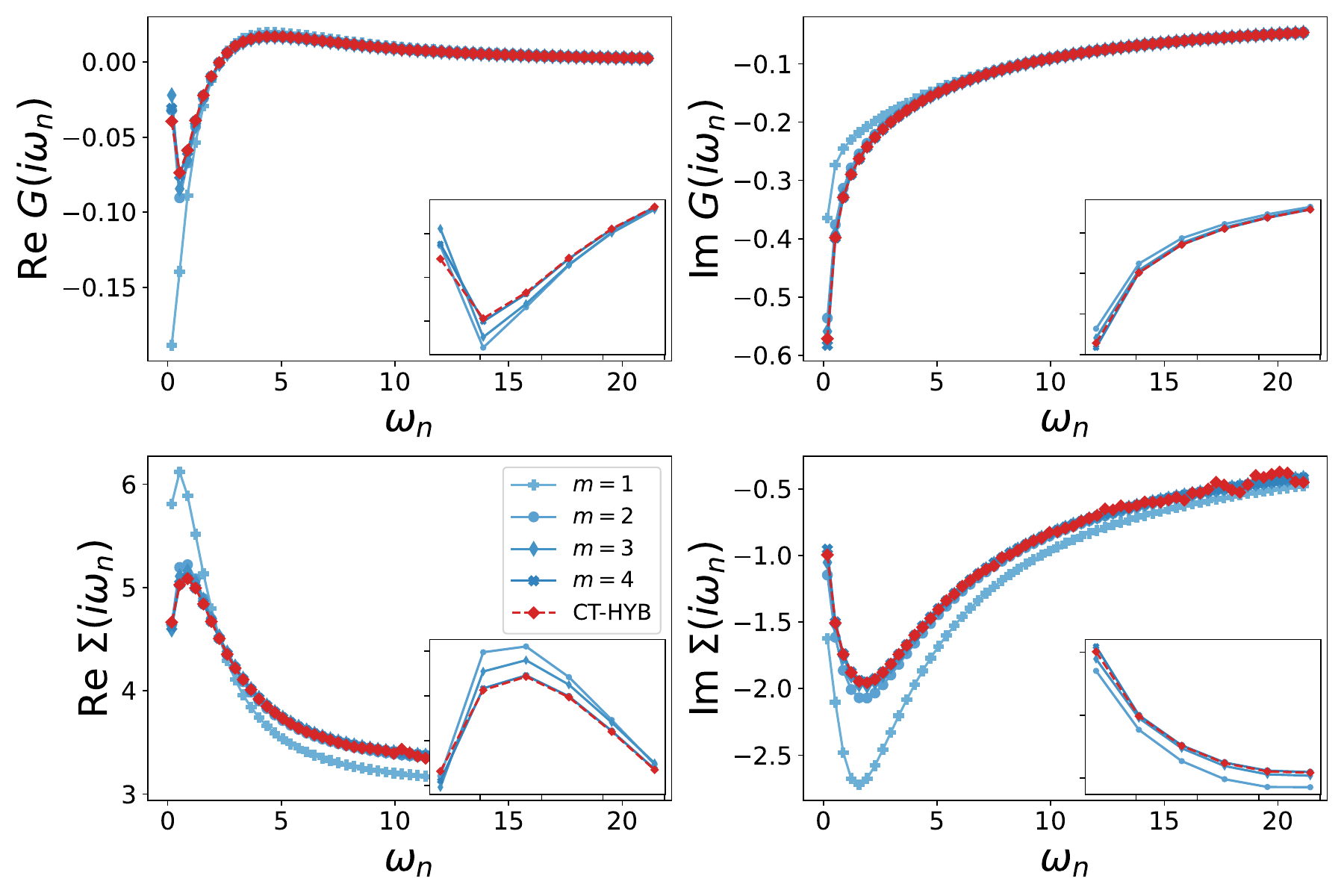}
    \caption{Matsubara Green's function $G(i\omega_n)$ and self-energy $\Sigma(i\omega_n)$ for the doped Mott insulator at $U=5$ and $\beta=18$, with chemical potential corresponding to an electron doping of approximately $10\%$ with respect to half-filling. Insets show the first six positive Matsubara frequencies.}
    \label{fig:G_Sigma_iw_doping}
\end{figure}
\begin{figure*}[t]
    \centering
    \begin{minipage}{0.8\textwidth}
        \centering
        \includegraphics[width=\textwidth]{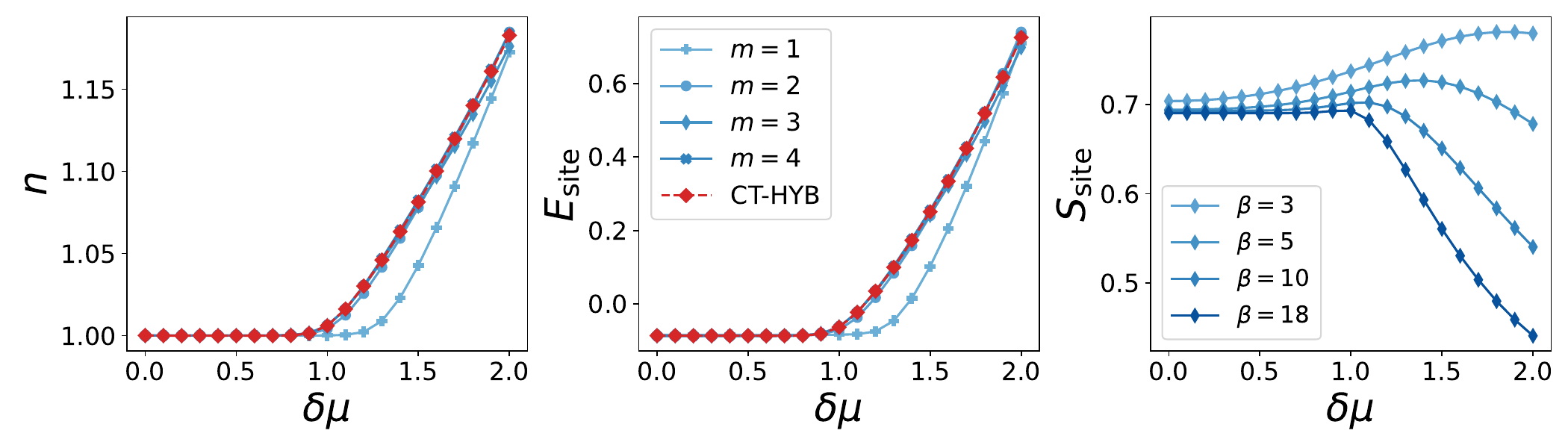}
        \caption{Occupation number, total energy per site, and entropy as functions of the chemical-potential deviation from half-filling $\delta \mu$ for a doped Mott insulator at $U=5$ and $\beta=18$. The plateau around half-filling in $n$ and $E_{\text{site}}$ is a signature of the Mott gap, which is overestimated at low expansion orders.
        The entropy is computed with a third-order expansion for different temperatures. It has a local maximum in the lightly doped regime, reflecting the competition between localized and itinerant electronic behavior.}
        \label{fig:nocc&Esite&Entropy_doping}
    \end{minipage}
\end{figure*}
\subsection{Away from half-filling}
To show that our conclusions extend to the doped case, we consider the Mott insulating solution at $U=5$ and $\beta=18$, doped with electrons via the chemical potential $\mu = U/2 + \delta \mu$, with $\delta \mu >0$. 
In Fig.~\ref{fig:G_Sigma_iw_doping} we show the Matsubara Green's function and self-energy for a value of $\mu$ corresponding to an approximately $10\%$ electron doping with respect to half-filling. The real part is no longer zero by particle-hole symmetry. In the metallic regime at low temperature, we observe the same limitations discussed for the undoped case, e.g. non-monotonic convergence of the self-energy and Green's function at low frequencies.

In Fig.~\ref{fig:nocc&Esite&Entropy_doping}, we show the occupation number and total energy per site as a function of the $\delta \mu$. Both quantities show a plateau around half-filling, which is a signature of the Mott gap. Low-order expansions overestimate the interaction effects, and consequently the plateau size in the Mott gap. 

An intriguing aspect of the doped Mott insulator, which is accessible with the XCA solver, is the behavior of the entropy across the doping-driven Mott transition. In Fig.~\ref{fig:nocc&Esite&Entropy_doping}, we show the entropy as a function of $\delta \mu$. In the insulating solution, the entropy remains close to its half-filled value until the Hubbard bands begin to be doped. At that point, it increases as charge fluctuations become more pronounced. This reflects the larger number of accessible states in the lightly doped Mott insulator compared with the half-filled case, owing to the presence of mobile charge carriers. Upon further doping, the system crosses over toward a more metallic regime, in which the entropy decreases again as electronic coherence is progressively restored and localization effects are reduced. The resulting local maximum of the entropy in the lightly doped regime reflects the competition between localized and itinerant electronic behavior, and is a manifestation of strong electronic correlations. This effect becomes progressively less pronounced as the temperature is lowered, consistent with the enhanced coherence of the low-temperature metallic state.

For doped solutions, we must consider the determination of the high-frequency limit of the real part of the self-energy, the Hartree shift
\begin{equation}
    \Sigma_H \equiv \mathrm{Re}\,\Sigma_{\sigma}(i\omega_n \to \infty) = U\langle n_{\bar\sigma}\rangle.
\end{equation}
At half-filling, particle-hole symmetry enforces the correct value $U/2$ of the Hartree shift, independent of the expansion order. Away from half-filling, $\Sigma_H$ must be determined with care. This quantity is required, for instance, to correctly embed the DMFT self-energy in a DFT+DMFT calculation accounting for the double-counting correction, or to represent the self-energy in the DLR basis, for which the correct high-frequency limit must be supplied as input~\cite{labollita25}.

We consider two methods of determining $\Sigma_H$. The first is the operator estimator, which evaluates the Hartree term directly as
\begin{equation}
    \Sigma_H = U\langle n_{\bar\sigma}\rangle.
\end{equation}
The second is a tail fit: since
\begin{equation}
    \mathrm{Re}\,\Sigma(i\omega_n)
    \to \Sigma_H + \mathcal{O}(\omega_n^{-2})
\end{equation}
at large frequencies, $\Sigma_H$ can be extracted by fitting the asymptotic behavior of the self-energy. In an exact solver, the two procedures must agree. In an approximate solver, their discrepancy provides a measure of the systematic error introduced by truncating the diagrammatic expansion.

\begin{figure}[tbp]
    \centering
    \includegraphics[width=0.48\textwidth]{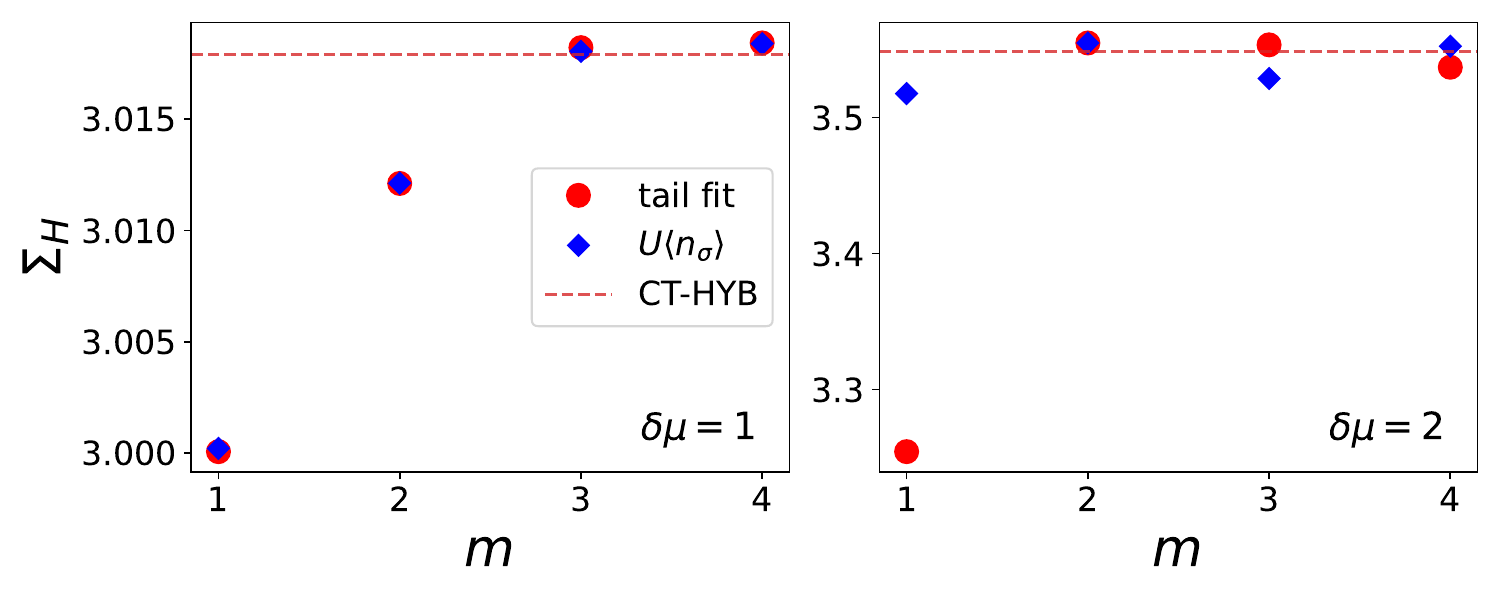}
    \caption{Hartree shift $\Sigma_H = \mathrm{Re}\,\Sigma(i\omega_n\!\to\!\infty)$ for the doped Mott insulator at $U=5$ and $\beta=18$, as a function of the expansion order. Two estimates are compared: the operator estimator $\Sigma_H = U\langle n_{\bar\sigma}\rangle$, and the value obtained from a tail fit of $\mathrm{Re}\,\Sigma(i\omega_n)$. Horizontal dashed line indicates the CT-HYB reference result. The tail fit estimate follows the actual high-frequency limit of the approximate XCA self-energy and can differ from $U\langle n_{\bar\sigma}\rangle$ at finite expansion order.}
    \label{fig:ReSigmaHartree}
\end{figure}

The tail fit estimate can be performed with high precision since the XCA self-energy is free of stochastic noise. Nevertheless, a clear discrepancy between the two estimates is visible in Fig.~\ref{fig:ReSigmaHartree}: at finite expansion order, the tail fit value of $\Sigma_H$ does not coincide with $U\langle n_{\bar\sigma}\rangle$, and the mismatch decreases but does not vanish as the order is increased. Indeed, a truncated skeleton expansion does not exactly satisfy the high-frequency sum rules of the interacting Green's function~\cite{Ruegg2013}. The deviation of the XCA results from the CT-HYB reference in Fig.~\ref{fig:ReSigmaHartree} therefore has two distinct origins. First, the tail fit and operator estimates differ because they are affected by different truncations: $\langle n_{\bar\sigma}\rangle$ is obtained directly from the pseudoparticle propagators computed at a given order, whereas the single-particle Green's function, and hence $\Sigma(i\omega_n)$, requires a further diagrammatic expansion (see Sec.~\ref{sec:static_thermo}) which introduces an additional truncation error in its high-frequency limit. Second, the operator estimate itself differs from the CT-HYB value, since XCA is an approximate solver and $\langle n_{\bar\sigma}\rangle$ carries a residual truncation error at finite order, albeit smaller than that of the dynamical quantities. The operator estimator $U\langle n_{\bar\sigma}\rangle$ converges more rapidly to the correct physical value, and is therefore preferable when the Hartree shift is needed as a standalone observable. By contrast, when the goal is to use the XCA self-energy in an internally consistent manner---for example, to represent it in the DLR basis or to extract the double-counting correction in a DFT+DMFT calculation---the tail fit estimate should be used, because it reflects the high-frequency behavior of the approximate $\Sigma(i\omega_n)$. The two estimates are therefore complementary.

\section{Conclusion}

We have assessed the strengths and limitations of XCA, a strong-coupling impurity solver based on a bold hybridization expansion around the atomic limit. After providing a self-contained derivation of the underlying pseudoparticle formalism, we have benchmarked XCA up to fifth order against CT-HYB for the single-band Hubbard model across the metal to Mott insulator transition.

In the Mott insulating regime, which is adiabatically connected to the atomic limit, convergence is rapid: at third order, both dynamical and static quantities lie within the statistical uncertainty of CT-HYB, at a computational cost reduced by roughly three orders of magnitude. In the metal, the convergence of low-frequency dynamical quantities is slower and possibly nonmonotonic, reflecting the known tendency of finite-order strong-coupling expansions to flow toward a spurious over-screened Kondo-like regime rather than a Fermi liquid~\cite{Kroha2005, Cox1993, Sposetti2016, Parcollet1997, Parcollet1998}.

On the other hand, static and thermodynamic quantities converge rapidly, even in the metallic regime, since they are obtained directly from the pseudoparticle propagators without a further diagrammatic expansion. Among them, the free energy and entropy are of particular interest. XCA gives direct access to both from a single calculation, avoiding the thermodynamic integration required by stochastic solvers. We exploit this feature to locate the first-order Mott transition from the free-energy crossing of the coexisting metallic and insulating solutions.

Taken together, these results establish XCA as a fast solver complementary to stochastic methods, particularly promising for insulating regimes and for static and thermodynamic quantities. Its low cost makes it well suited for phase-diagram scans and high-throughput DMFT calculations across materials databases, for which numerically exact solvers can be reserved for selected points.

The same features make XCA attractive beyond the single-band case studied here. Since it does not suffer from the sign problem, it is a promising approach for multiorbital systems with off-diagonal hybridization. Its low cost could further support data-driven approaches to impurity solving~\cite{Valenti2026}, while direct access to thermodynamic potentials opens the way for systematic studies of phase stability in realistic correlated materials.

\begin{acknowledgments}
We acknowledge insightful discussions with S. Giuli, I. Park, N. Wentzell, and especially H. U. R. Strand. The Flatiron Institute is a division of the Simons Foundation.
\end{acknowledgments}

\appendix

\section{Commutation relations of impurity field operators in the pseudoparticle space}
\label{app:commutation_relations}

We show that the mixed pseudoparticle statistics
\eqref{eq:pp_statistics} is precisely the choice for which the bilinear
representation \eqref{eq:bilinear_representation} reproduces the canonical
anticommutation relations of the impurity operators on the physical
subspace $\mathcal{H}_{\mathrm{phys}}$.
We first note that the matrix elements $F^a_{\gamma\nu} = \bra{\gamma} c^{}_a
\ket{\nu}$ are nonzero only if $n_\gamma = n_\nu - 1$, i.e., only if the states
$\ket{\gamma}$ and $\ket{\nu}$ have opposite electron number parity. We have
\begin{subequations} \label{eq:chat_anticommutators}
    \begin{align}
        \{\hat{c}^{}_a, \hat{c}_b^\dagger\}
        &= \sum_{\gamma_1\gamma_2\gamma_3\gamma_4} F^a_{\gamma_1\gamma_2} (F_{\gamma_4\gamma_3}^{b})^*\,
          \{\hat{p}_{\gamma_1}^\dagger \hat{p}^{}_{\gamma_2}, \hat{p}_{\gamma_3}^\dagger \hat{p}^{}_{\gamma_4}\}, \label{eq:ccdag_anticommutator} \\
        \{\hat{c}^{}_a, \hat{c}^{}_b\}
        &= \sum_{\gamma_1\gamma_2\gamma_3\gamma_4} F^a_{\gamma_1\gamma_2} F^b_{\gamma_3\gamma_4}\,
          \{\hat{p}_{\gamma_1}^\dagger \hat{p}^{}_{\gamma_2}, \hat{p}_{\gamma_3}^\dagger \hat{p}^{}_{\gamma_4}\}. \label{eq:cc_anticommutator}
    \end{align}
\end{subequations}
The commutation relations \eqref{eq:pp_statistics}
give
\begin{equation} \label{eq:p_products}
    \begin{aligned}
    (\hat{p}_{\gamma_1}^\dagger \hat{p}^{}_{\gamma_2})(\hat{p}_{\gamma_3}^\dagger \hat{p}^{}_{\gamma_4})
    &= \zeta_{\gamma_2\gamma_3}\zeta_{\gamma_1\gamma_3}\zeta_{\gamma_2\gamma_4}\,
      \hat{p}_{\gamma_3}^\dagger \hat{p}_{\gamma_1}^\dagger \hat{p}^{}_{\gamma_4} \hat{p}^{}_{\gamma_2}\\
    &\quad + \delta_{\gamma_2\gamma_3}\, \hat{p}_{\gamma_1}^\dagger \hat{p}^{}_{\gamma_4},\\
    (\hat{p}_{\gamma_3}^\dagger \hat{p}^{}_{\gamma_4})(\hat{p}_{\gamma_1}^\dagger \hat{p}^{}_{\gamma_2})
    &= \zeta_{\gamma_4\gamma_1}\,
      \hat{p}_{\gamma_3}^\dagger \hat{p}_{\gamma_1}^\dagger \hat{p}^{}_{\gamma_4} \hat{p}^{}_{\gamma_2}
      + \delta_{\gamma_4\gamma_1}\, \hat{p}_{\gamma_3}^\dagger \hat{p}^{}_{\gamma_2}.
    \end{aligned}
\end{equation}
Note that
\begin{equation}
\begin{aligned}
    (\zeta_{\gamma_2\gamma_3}\zeta_{\gamma_1\gamma_3}\zeta_{\gamma_2\gamma_4} &+ \zeta_{\gamma_4\gamma_1}) \zeta_{\gamma_4\gamma_1}\\
    & = \zeta_{\gamma_2\gamma_3}\zeta_{\gamma_1\gamma_3}\zeta_{\gamma_2\gamma_4}\zeta_{\gamma_4\gamma_1} + \zeta_{\gamma_4\gamma_1}^2 \\
    &= (-1)^{(n_{\gamma_1} + n_{\gamma_2})(n_{\gamma_3} + n_{\gamma_4})} + 1 = 0,
\end{aligned}
\end{equation}
since $n_{\gamma_1} + n_{\gamma_2}$ and $n_{\gamma_3} + n_{\gamma_4}$ are both odd in the non-zero terms of \eqref{eq:chat_anticommutators}. Since $\zeta_{\gamma_4\gamma_1} = \pm 1$, this implies $\zeta_{\gamma_2\gamma_3}\zeta_{\gamma_1\gamma_3}\zeta_{\gamma_2\gamma_4} + \zeta_{\gamma_4\gamma_1} = 0$, so \eqref{eq:p_products} yields
\begin{equation}
    \{ \hat{p}_{\gamma_1}^\dagger \hat{p}^{}_{\gamma_2},\, \hat{p}_{\gamma_3}^\dagger \hat{p}^{}_{\gamma_4} \}
    = \delta_{\gamma_2\gamma_3}\, \hat{p}_{\gamma_1}^\dagger \hat{p}^{}_{\gamma_4}
    + \delta_{\gamma_4\gamma_1}\, \hat{p}_{\gamma_3}^\dagger \hat{p}^{}_{\gamma_2}.
    \label{eq:bilinear_anticommutator}
\end{equation}
Substituting \eqref{eq:bilinear_anticommutator} into \eqref{eq:ccdag_anticommutator} yields
\begin{equation}
    \begin{aligned}
    \{ \hat{c}^{}_a, \hat{c}_b^\dagger \} = &\sum_{\gamma_1\gamma_2\gamma_4} F^a_{\gamma_1\gamma_2} (F_{\gamma_4\gamma_2}^{b})^*\, \hat{p}_{\gamma_1}^\dagger \hat{p}^{}_{\gamma_4} \\
    &+ \sum_{\gamma_1\gamma_2\gamma_3} F^a_{\gamma_1\gamma_2} (F_{\gamma_1\gamma_3}^{b})^*\, \hat{p}_{\gamma_3}^\dagger \hat{p}^{}_{\gamma_2}.
    \end{aligned}
\end{equation}
We have $\sum_{\gamma_2} F^a_{\gamma_1\gamma_2} (F_{\gamma_4\gamma_2}^{b})^* = \bra{\gamma_1} c^{}_a c_b^\dagger \ket{\gamma_4}$ and $\sum_{\gamma_1} F^a_{\gamma_1\gamma_2} (F_{\gamma_1\gamma_3}^{b})^* = \bra{\gamma_3} c_b^\dagger c^{}_a \ket{\gamma_2}$, so relabeling indices in the second term gives
\begin{equation} \label{eq:car_Q}
    \begin{aligned}
    \{ \hat{c}^{}_a, \hat{c}_b^\dagger \}
    &= \sum_{\gamma\nu} \bra{\gamma} \{ c^{}_a, c_b^\dagger \} \ket{\nu}\,
      \hat{p}_\gamma^\dagger \hat{p}^{}_\nu \\
    &= \delta_{ab}\, \sum_\gamma \hat{p}_\gamma^\dagger \hat{p}^{}_\gamma
    = \delta_{ab}\, \hat{Q}.
    \end{aligned}
\end{equation}
Similarly,
\begin{equation}
    \{ \hat{c}^{}_a, \hat{c}^{}_b \}
    = \sum_{\gamma\nu} \bra{\gamma} \{ c^{}_a, c^{}_b \} \ket{\nu}\,
      \hat{p}_\gamma^\dagger \hat{p}^{}_\nu
    = 0.
\end{equation}

\section{Alternative proof of Eqs.~(\ref{eq:O_phys_from_G}) and (\ref{eq:Z_AIM_from_G})}
\label{app:projected_G}

We use the notation of Sec.~\ref{sec:physical_quantities}: $\mathcal{B}_{Q=0}=\{\ket{\mathrm{vac}}\}\otimes\mathcal{B}_{\mathrm{bath}}$ is an orthonormal basis of the zero-pseudoparticle sector, and $\mathcal{B}_{Q=1}=\mathcal{B}_{\mathrm{phys}}\otimes\mathcal{B}_{\mathrm{bath}}$ is an orthonormal basis of the physical sector. Since $[\hat{H}_{\mathrm{AIM}},\hat{Q}]=0$, both sectors are left invariant by $e^{-\tau\hat{H}_{\mathrm{AIM}}}$.

Writing out the Heisenberg-picture operator, $e^{-\beta\hat{H}_{\mathrm{AIM}}}\hat{p}^{}_\gamma(\tau) = e^{-(\beta-\tau)\hat{H}_{\mathrm{AIM}}}\hat{p}^{}_\gamma e^{-\tau\hat{H}_{\mathrm{AIM}}}$, and taking the limit $\tau\to\beta^-$ in Eq.~\eqref{eq:projected_G_main}, we obtain
\begin{equation}
    \mathcal{G}_{\nu\gamma}(\beta) = -\frac{1}{Z_{\mathrm{bath}}} \sum_{\ket{\psi}\in\mathcal{B}_{Q=0}} \bra{\psi} \hat{p}^{}_\nu\, e^{-\beta\hat{H}_{\mathrm{AIM}}}\, \hat{p}^\dagger_\gamma \ket{\psi}.
    \label{eq:G_beta_app}
\end{equation}
To move the trace in Eq.~\eqref{eq:G_beta_app} from the zero- to the one-pseudoparticle subspace, we define $\hat{A}\equiv\hat{p}^{}_\nu$ and $\hat{B}\equiv e^{-\beta\hat{H}_{\mathrm{AIM}}}\hat{p}^\dagger_\gamma$. Since $\hat{p}^\dagger_\gamma$ ($\hat{p}^{}_\nu$) raises (lowers) the pseudoparticle number by one, and $e^{-\beta\hat{H}_{\mathrm{AIM}}}$ conserves it, $\hat{A}$ maps $\mathcal{H}_{\mathrm{phys}}\otimes\mathcal{H}_{\mathrm{bath}}$ into $\ket{\mathrm{vac}}\otimes\mathcal{H}_{\mathrm{bath}}$, while $\hat{B}$ maps $\ket{\mathrm{vac}}\otimes\mathcal{H}_{\mathrm{bath}}$ into $\mathcal{H}_{\mathrm{phys}}\otimes\mathcal{H}_{\mathrm{bath}}$. Writing the trace explicitly, we find
\begin{equation}
    \begin{aligned}
    \sum_{\ket{\psi}\in\mathcal{B}_{Q=0}} \bra{\psi}\hat{A}\hat{B}\ket{\psi}
    &= \sum_{\substack{\ket{\psi}\in\mathcal{B}_{Q=0} \\ \ket{\phi}\in\mathcal{B}_{Q=1}}} \bra{\psi}\hat{A}\ket{\phi}\bra{\phi}\hat{B}\ket{\psi} \\
    &= \sum_{\ket{\phi}\in\mathcal{B}_{Q=1}} \bra{\phi}\hat{B}\hat{A}\ket{\phi}\\
    &= \Tr_{\mathrm{phys}}\bigl(\hat{B}\hat{A}\bigr) ,
    \end{aligned}
    \label{eq:sector_change_app}
\end{equation}
where in the first line we inserted the completeness relation $\sum_{\ket{\phi}\in\mathcal{B}_{Q=1}}\ket{\phi}\bra{\phi}$, which acts as the identity on $\hat{B}\ket{\psi}$, and in the second line we used the completeness relation $\sum_{\ket{\psi}\in\mathcal{B}_{Q=0}}\ket{\psi}\bra{\psi}$, which acts as the identity on $\hat{A}\ket{\phi}$. Using Eq.~\eqref{eq:sector_change_app} in Eq.~\eqref{eq:G_beta_app}, we obtain
\begin{equation}
    \Tr_{\mathrm{phys}}\left( e^{-\beta\hat{H}_{\mathrm{AIM}}}\, \hat{p}^\dagger_\gamma \hat{p}^{}_\nu \right) = -Z_{\mathrm{bath}}\, \mathcal{G}_{\nu\gamma}(\beta).
    \label{eq:trace_phys_from_G_app}
\end{equation}
Multiplying Eq.~\eqref{eq:trace_phys_from_G_app} by $\mathcal{O}_{\gamma\nu}$ and summing over $\gamma$ and $\nu$, we obtain the numerator of Eq.~\eqref{eq:physical_average}:
\begin{equation}
    \Tr_{\mathrm{phys}}\left( e^{-\beta\hat{H}_{\mathrm{AIM}}}\, \hat{\mathcal{O}} \right) = -Z_{\mathrm{bath}} \sum_{\gamma\nu} \mathcal{O}_{\gamma\nu}\, \mathcal{G}_{\nu\gamma}(\beta).
\end{equation}
The particular choice $\mathcal{O}_{\gamma\nu}=\delta_{\gamma\nu}$ corresponds to $\hat{\mathcal{O}}=\hat{Q}$, which acts as the identity on $\mathcal{H}_{\mathrm{phys}}\otimes\mathcal{H}_{\mathrm{bath}}$, and yields Eq.~\eqref{eq:Z_AIM_from_G}. Taking the ratio of the two expressions, $Z_{\mathrm{bath}}$ cancels and we recover Eq.~\eqref{eq:O_phys_from_G}.

\section{Lattice free energy on the Bethe lattice}
\label{app:f_latt_Bethe}
In this appendix we derive Eq.~\eqref{f_latt_Bethe} for the semicircular density of states of the Bethe lattice with half-bandwidth $D$. Introducing $\zeta_\sigma \equiv i\omega_n + \mu - \Sigma_\sigma(i\omega_n)$ and dropping the frequency arguments for brevity, the local Green's function is given by
\begin{equation}
    G_{\mathrm{loc},\sigma} = \int d\epsilon\, \frac{D_0(\epsilon)}{\zeta_\sigma - \epsilon} = \frac{2}{D^2}\left(\zeta_\sigma - \sqrt{\zeta_\sigma^2 - D^2}\right),
\end{equation}
where the branch of the square root is chosen such that $G_{\mathrm{loc},\sigma} \sim 1/\zeta_\sigma$ for $|\zeta_\sigma| \to \infty$. Isolating the square root and squaring both sides, we find that $G_{\mathrm{loc},\sigma}$ satisfies the quadratic equation
\begin{equation}
    \frac{D^2}{4} G_{\mathrm{loc},\sigma}^2 - \zeta_\sigma G_{\mathrm{loc},\sigma} + 1 = 0,
\end{equation}
which gives $\zeta_\sigma$ as an explicit function of the local Green's function,
\begin{equation}
    \zeta_\sigma =\frac{1}{G_{\mathrm{loc},\sigma}} + \frac{D^2}{4} G_{\mathrm{loc},\sigma}.
    \label{eq:zeta_Bethe}
\end{equation}
The energy integral in Eq.~\eqref{f_latt_single_band} can then be evaluated by noting that its derivative with respect to $\zeta_\sigma$ is the local Green's function,
\begin{equation}
    \frac{\partial}{\partial \zeta_\sigma} \int d\epsilon\, D_0(\epsilon) \ln(\zeta_\sigma - \epsilon) = \int d\epsilon\, \frac{D_0(\epsilon)}{\zeta_\sigma - \epsilon} = G_{\mathrm{loc},\sigma}.
\end{equation}
Changing the integration variable from $\zeta_\sigma$ to $G_{\mathrm{loc},\sigma}$ by means of Eq.~\eqref{eq:zeta_Bethe}, i.e., $d\zeta_\sigma = (D^2/4 - G_{\mathrm{loc},\sigma}^{-2})\, dG_{\mathrm{loc},\sigma}$, we obtain
\begin{equation}
    \begin{aligned}
    & \int d\epsilon\, D_0(\epsilon) \ln(\zeta_\sigma - \epsilon) = \int G_{\mathrm{loc},\sigma}\, d\zeta_\sigma \\
    & \quad = \int \Bigl( \frac{D^2}{4} G_{\mathrm{loc},\sigma} - G_{\mathrm{loc},\sigma}^{-1} \Bigr)\, dG_{\mathrm{loc},\sigma} \\
    & \quad = - \ln G_{\mathrm{loc},\sigma} + \frac{D^2}{8} G_{\mathrm{loc},\sigma}^2.
    \end{aligned}
\end{equation}
Here the integration constant vanishes, since for $|\zeta_\sigma| \to \infty$ both sides behave as $\ln \zeta_\sigma$, given that $\int d\epsilon\, D_0(\epsilon) = 1$ and $G_{\mathrm{loc},\sigma} \sim 1/\zeta_\sigma$.
Inserting this result into Eq.~\eqref{f_latt_single_band}, the logarithms of the local Green's function cancel, and we obtain Eq.~\eqref{f_latt_Bethe}.


\begin{thebibliography}{49}%
\makeatletter
\providecommand \@ifxundefined [1]{%
 \@ifx{#1\undefined}
}%
\providecommand \@ifnum [1]{%
 \ifnum #1\expandafter \@firstoftwo
 \else \expandafter \@secondoftwo
 \fi
}%
\providecommand \@ifx [1]{%
 \ifx #1\expandafter \@firstoftwo
 \else \expandafter \@secondoftwo
 \fi
}%
\providecommand \natexlab [1]{#1}%
\providecommand \enquote  [1]{``#1''}%
\providecommand \bibnamefont  [1]{#1}%
\providecommand \bibfnamefont [1]{#1}%
\providecommand \citenamefont [1]{#1}%
\providecommand \href@noop [0]{\@secondoftwo}%
\providecommand \href [0]{\begingroup \@sanitize@url \@href}%
\providecommand \@href[1]{\@@startlink{#1}\@@href}%
\providecommand \@@href[1]{\endgroup#1\@@endlink}%
\providecommand \@sanitize@url [0]{\catcode `\\12\catcode `\$12\catcode `\&12\catcode `\#12\catcode `\^12\catcode `\_12\catcode `\%12\relax}%
\providecommand \@@startlink[1]{}%
\providecommand \@@endlink[0]{}%
\providecommand \url  [0]{\begingroup\@sanitize@url \@url }%
\providecommand \@url [1]{\endgroup\@href {#1}{\urlprefix }}%
\providecommand \urlprefix  [0]{URL }%
\providecommand \Eprint [0]{\href }%
\providecommand \doibase [0]{https://doi.org/}%
\providecommand \selectlanguage [0]{\@gobble}%
\providecommand \bibinfo  [0]{\@secondoftwo}%
\providecommand \bibfield  [0]{\@secondoftwo}%
\providecommand \translation [1]{[#1]}%
\providecommand \BibitemOpen [0]{}%
\providecommand \bibitemStop [0]{}%
\providecommand \bibitemNoStop [0]{.\EOS\space}%
\providecommand \EOS [0]{\spacefactor3000\relax}%
\providecommand \BibitemShut  [1]{\csname bibitem#1\endcsname}%
\let\auto@bib@innerbib\@empty
\bibitem [{\citenamefont {Metzner}\ and\ \citenamefont {Vollhardt}(1989)}]{Metzner1989}%
  \BibitemOpen
  \bibfield  {author} {\bibinfo {author} {\bibfnamefont {W.}~\bibnamefont {Metzner}}\ and\ \bibinfo {author} {\bibfnamefont {D.}~\bibnamefont {Vollhardt}},\ }\href {https://doi.org/10.1103/PhysRevLett.62.324} {\bibfield  {journal} {\bibinfo  {journal} {Phys. Rev. Lett.}\ }\textbf {\bibinfo {volume} {62}},\ \bibinfo {pages} {324} (\bibinfo {year} {1989})}\BibitemShut {NoStop}%
\bibitem [{\citenamefont {Georges}\ and\ \citenamefont {Kotliar}(1992)}]{Georges1992}%
  \BibitemOpen
  \bibfield  {author} {\bibinfo {author} {\bibfnamefont {A.}~\bibnamefont {Georges}}\ and\ \bibinfo {author} {\bibfnamefont {G.}~\bibnamefont {Kotliar}},\ }\bibfield  {journal} {\bibinfo  {journal} {Phys. Rev. B}\ }\textbf {\bibinfo {volume} {45}},\ \href {https://doi.org/10.1103/physrevb.45.6479} {10.1103/physrevb.45.6479} (\bibinfo {year} {1992})\BibitemShut {NoStop}%
\bibitem [{\citenamefont {Georges}\ \emph {et~al.}(1996)\citenamefont {Georges}, \citenamefont {Kotliar}, \citenamefont {Krauth},\ and\ \citenamefont {Rozenberg}}]{Georges1996}%
  \BibitemOpen
  \bibfield  {author} {\bibinfo {author} {\bibfnamefont {A.}~\bibnamefont {Georges}}, \bibinfo {author} {\bibfnamefont {G.}~\bibnamefont {Kotliar}}, \bibinfo {author} {\bibfnamefont {W.}~\bibnamefont {Krauth}},\ and\ \bibinfo {author} {\bibfnamefont {M.~J.}\ \bibnamefont {Rozenberg}},\ }\href {https://doi.org/10.1103/RevModPhys.68.13} {\bibfield  {journal} {\bibinfo  {journal} {Rev. Mod. Phys.}\ }\textbf {\bibinfo {volume} {68}},\ \bibinfo {pages} {13} (\bibinfo {year} {1996})}\BibitemShut {NoStop}%
\bibitem [{\citenamefont {Kotliar}\ \emph {et~al.}(2006)\citenamefont {Kotliar}, \citenamefont {Savrasov}, \citenamefont {Haule}, \citenamefont {Oudovenko}, \citenamefont {Parcollet},\ and\ \citenamefont {Marianetti}}]{Kotliar2006}%
  \BibitemOpen
  \bibfield  {author} {\bibinfo {author} {\bibfnamefont {G.}~\bibnamefont {Kotliar}}, \bibinfo {author} {\bibfnamefont {S.~Y.}\ \bibnamefont {Savrasov}}, \bibinfo {author} {\bibfnamefont {K.}~\bibnamefont {Haule}}, \bibinfo {author} {\bibfnamefont {V.~S.}\ \bibnamefont {Oudovenko}}, \bibinfo {author} {\bibfnamefont {O.}~\bibnamefont {Parcollet}},\ and\ \bibinfo {author} {\bibfnamefont {C.~A.}\ \bibnamefont {Marianetti}},\ }\href {https://doi.org/10.1103/revmodphys.78.865} {\bibfield  {journal} {\bibinfo  {journal} {Reviews of Modern Physics}\ }\textbf {\bibinfo {volume} {78}},\ \bibinfo {pages} {865–951} (\bibinfo {year} {2006})}\BibitemShut {NoStop}%
\bibitem [{\citenamefont {Kohn}\ \emph {et~al.}(1996)\citenamefont {Kohn}, \citenamefont {Becke},\ and\ \citenamefont {Parr}}]{Kohn1996}%
  \BibitemOpen
  \bibfield  {author} {\bibinfo {author} {\bibfnamefont {W.}~\bibnamefont {Kohn}}, \bibinfo {author} {\bibfnamefont {A.~D.}\ \bibnamefont {Becke}},\ and\ \bibinfo {author} {\bibfnamefont {R.~G.}\ \bibnamefont {Parr}},\ }\href {https://doi.org/10.1021/jp960669l} {\bibfield  {journal} {\bibinfo  {journal} {The Journal of Physical Chemistry}\ }\textbf {\bibinfo {volume} {100}},\ \bibinfo {pages} {12974–12980} (\bibinfo {year} {1996})}\BibitemShut {NoStop}%
\bibitem [{\citenamefont {Jones}(2015)}]{Jones2015}%
  \BibitemOpen
  \bibfield  {author} {\bibinfo {author} {\bibfnamefont {R.}~\bibnamefont {Jones}},\ }\href {https://doi.org/10.1103/revmodphys.87.897} {\bibfield  {journal} {\bibinfo  {journal} {Reviews of Modern Physics}\ }\textbf {\bibinfo {volume} {87}},\ \bibinfo {pages} {897–923} (\bibinfo {year} {2015})}\BibitemShut {NoStop}%
\bibitem [{\citenamefont {Valenti}\ \emph {et~al.}(2026)\citenamefont {Valenti}, \citenamefont {Park}, \citenamefont {Georges}, \citenamefont {Millis},\ and\ \citenamefont {Parcollet}}]{Valenti2026}%
  \BibitemOpen
  \bibfield  {author} {\bibinfo {author} {\bibfnamefont {A.}~\bibnamefont {Valenti}}, \bibinfo {author} {\bibfnamefont {I.}~\bibnamefont {Park}}, \bibinfo {author} {\bibfnamefont {A.}~\bibnamefont {Georges}}, \bibinfo {author} {\bibfnamefont {A.~J.}\ \bibnamefont {Millis}},\ and\ \bibinfo {author} {\bibfnamefont {O.}~\bibnamefont {Parcollet}},\ }\href {https://doi.org/10.48550/ARXIV.2603.15741} {\bibinfo {title} {Neural-network quantum embedding solvers for correlated materials}} (\bibinfo {year} {2026})\BibitemShut {NoStop}%
\bibitem [{\citenamefont {Werner}\ \emph {et~al.}(2006)\citenamefont {Werner}, \citenamefont {Comanac}, \citenamefont {{de' Medici}}, \citenamefont {Troyer},\ and\ \citenamefont {Millis}}]{WernerComanac2006}%
  \BibitemOpen
  \bibfield  {author} {\bibinfo {author} {\bibfnamefont {P.}~\bibnamefont {Werner}}, \bibinfo {author} {\bibfnamefont {A.}~\bibnamefont {Comanac}}, \bibinfo {author} {\bibfnamefont {L.}~\bibnamefont {{de' Medici}}}, \bibinfo {author} {\bibfnamefont {M.}~\bibnamefont {Troyer}},\ and\ \bibinfo {author} {\bibfnamefont {A.~J.}\ \bibnamefont {Millis}},\ }\href {https://doi.org/10.1103/PhysRevLett.97.076405} {\bibfield  {journal} {\bibinfo  {journal} {Phys. Rev. Lett.}\ }\textbf {\bibinfo {volume} {97}},\ \bibinfo {pages} {076405} (\bibinfo {year} {2006})}\BibitemShut {NoStop}%
\bibitem [{\citenamefont {Werner}\ and\ \citenamefont {Millis}(2006)}]{WernerMillis2006}%
  \BibitemOpen
  \bibfield  {author} {\bibinfo {author} {\bibfnamefont {P.}~\bibnamefont {Werner}}\ and\ \bibinfo {author} {\bibfnamefont {A.~J.}\ \bibnamefont {Millis}},\ }\href {https://doi.org/10.1103/PhysRevB.74.155107} {\bibfield  {journal} {\bibinfo  {journal} {Phys. Rev. B}\ }\textbf {\bibinfo {volume} {74}},\ \bibinfo {pages} {155107} (\bibinfo {year} {2006})}\BibitemShut {NoStop}%
\bibitem [{\citenamefont {Seth}\ \emph {et~al.}(2016)\citenamefont {Seth}, \citenamefont {Krivenko}, \citenamefont {Ferrero},\ and\ \citenamefont {Parcollet}}]{Seth2016}%
  \BibitemOpen
  \bibfield  {author} {\bibinfo {author} {\bibfnamefont {P.}~\bibnamefont {Seth}}, \bibinfo {author} {\bibfnamefont {I.}~\bibnamefont {Krivenko}}, \bibinfo {author} {\bibfnamefont {M.}~\bibnamefont {Ferrero}},\ and\ \bibinfo {author} {\bibfnamefont {O.}~\bibnamefont {Parcollet}},\ }\href {https://doi.org/10.1016/j.cpc.2015.10.023} {\bibfield  {journal} {\bibinfo  {journal} {Comput. Phys. Commun.}\ }\textbf {\bibinfo {volume} {200}},\ \bibinfo {pages} {274} (\bibinfo {year} {2016})}\BibitemShut {NoStop}%
\bibitem [{\citenamefont {Boehnke}\ \emph {et~al.}(2011)\citenamefont {Boehnke}, \citenamefont {Hafermann}, \citenamefont {Ferrero}, \citenamefont {Lechermann},\ and\ \citenamefont {Parcollet}}]{triqs_ctqmc_solver_legendre}%
  \BibitemOpen
  \bibfield  {author} {\bibinfo {author} {\bibfnamefont {L.}~\bibnamefont {Boehnke}}, \bibinfo {author} {\bibfnamefont {H.}~\bibnamefont {Hafermann}}, \bibinfo {author} {\bibfnamefont {M.}~\bibnamefont {Ferrero}}, \bibinfo {author} {\bibfnamefont {F.}~\bibnamefont {Lechermann}},\ and\ \bibinfo {author} {\bibfnamefont {O.}~\bibnamefont {Parcollet}},\ }\href {https://doi.org/10.1103/PhysRevB.84.075145} {\bibfield  {journal} {\bibinfo  {journal} {Phys. Rev. B}\ }\textbf {\bibinfo {volume} {84}},\ \bibinfo {pages} {075145} (\bibinfo {year} {2011})}\BibitemShut {NoStop}%
\bibitem [{\citenamefont {Parcollet}\ \emph {et~al.}(2015)\citenamefont {Parcollet}, \citenamefont {Ferrero}, \citenamefont {Ayral}, \citenamefont {Hafermann}, \citenamefont {Krivenko}, \citenamefont {Messio},\ and\ \citenamefont {Seth}}]{parcollet15}%
  \BibitemOpen
  \bibfield  {author} {\bibinfo {author} {\bibfnamefont {O.}~\bibnamefont {Parcollet}}, \bibinfo {author} {\bibfnamefont {M.}~\bibnamefont {Ferrero}}, \bibinfo {author} {\bibfnamefont {T.}~\bibnamefont {Ayral}}, \bibinfo {author} {\bibfnamefont {H.}~\bibnamefont {Hafermann}}, \bibinfo {author} {\bibfnamefont {I.}~\bibnamefont {Krivenko}}, \bibinfo {author} {\bibfnamefont {L.}~\bibnamefont {Messio}},\ and\ \bibinfo {author} {\bibfnamefont {P.}~\bibnamefont {Seth}},\ }\href {https://doi.org/http://dx.doi.org/10.1016/j.cpc.2015.04.023} {\bibfield  {journal} {\bibinfo  {journal} {Comput. Phys. Commun.}\ }\textbf {\bibinfo {volume} {196}},\ \bibinfo {pages} {398} (\bibinfo {year} {2015})}\BibitemShut {NoStop}%
\bibitem [{\citenamefont {Barnes}(1976)}]{Barnes1976}%
  \BibitemOpen
  \bibfield  {author} {\bibinfo {author} {\bibfnamefont {S.~E.}\ \bibnamefont {Barnes}},\ }\href {https://doi.org/10.1088/0305-4608/6/7/026} {\bibfield  {journal} {\bibinfo  {journal} {J. Phys. F: Met. Phys.}\ }\textbf {\bibinfo {volume} {6}},\ \bibinfo {pages} {1375} (\bibinfo {year} {1976})}\BibitemShut {NoStop}%
\bibitem [{\citenamefont {Coleman}(1984)}]{Coleman1984}%
  \BibitemOpen
  \bibfield  {author} {\bibinfo {author} {\bibfnamefont {P.}~\bibnamefont {Coleman}},\ }\href {https://doi.org/10.1103/PhysRevB.29.3035} {\bibfield  {journal} {\bibinfo  {journal} {Phys. Rev. B}\ }\textbf {\bibinfo {volume} {29}},\ \bibinfo {pages} {3035} (\bibinfo {year} {1984})}\BibitemShut {NoStop}%
\bibitem [{\citenamefont {Eckstein}\ and\ \citenamefont {Werner}(2010)}]{Eckstein2010}%
  \BibitemOpen
  \bibfield  {author} {\bibinfo {author} {\bibfnamefont {M.}~\bibnamefont {Eckstein}}\ and\ \bibinfo {author} {\bibfnamefont {P.}~\bibnamefont {Werner}},\ }\href {https://doi.org/10.1103/PhysRevB.82.115115} {\bibfield  {journal} {\bibinfo  {journal} {Phys. Rev. B}\ }\textbf {\bibinfo {volume} {82}},\ \bibinfo {pages} {115115} (\bibinfo {year} {2010})}\BibitemShut {NoStop}%
\bibitem [{\citenamefont {Kuramoto}(1983)}]{Kuramoto1983}%
  \BibitemOpen
  \bibfield  {author} {\bibinfo {author} {\bibfnamefont {Y.}~\bibnamefont {Kuramoto}},\ }\href {https://doi.org/10.1007/BF01578246} {\bibfield  {journal} {\bibinfo  {journal} {Z. Phys. B}\ }\textbf {\bibinfo {volume} {53}},\ \bibinfo {pages} {37} (\bibinfo {year} {1983})}\BibitemShut {NoStop}%
\bibitem [{\citenamefont {Grewe}(1983)}]{Grewe1983}%
  \BibitemOpen
  \bibfield  {author} {\bibinfo {author} {\bibfnamefont {N.}~\bibnamefont {Grewe}},\ }\href {https://doi.org/10.1007/BF01436289} {\bibfield  {journal} {\bibinfo  {journal} {Z. Phys. B}\ }\textbf {\bibinfo {volume} {53}},\ \bibinfo {pages} {271} (\bibinfo {year} {1983})}\BibitemShut {NoStop}%
\bibitem [{\citenamefont {Bickers}(1987)}]{Bickers1987}%
  \BibitemOpen
  \bibfield  {author} {\bibinfo {author} {\bibfnamefont {N.~E.}\ \bibnamefont {Bickers}},\ }\href {https://doi.org/10.1103/RevModPhys.59.845} {\bibfield  {journal} {\bibinfo  {journal} {Rev. Mod. Phys.}\ }\textbf {\bibinfo {volume} {59}},\ \bibinfo {pages} {845} (\bibinfo {year} {1987})}\BibitemShut {NoStop}%
\bibitem [{\citenamefont {Pruschke}\ and\ \citenamefont {Grewe}(1989)}]{Pruschke1989}%
  \BibitemOpen
  \bibfield  {author} {\bibinfo {author} {\bibfnamefont {T.}~\bibnamefont {Pruschke}}\ and\ \bibinfo {author} {\bibfnamefont {N.}~\bibnamefont {Grewe}},\ }\href {https://doi.org/10.1007/BF01311391} {\bibfield  {journal} {\bibinfo  {journal} {Z. Phys. B}\ }\textbf {\bibinfo {volume} {74}},\ \bibinfo {pages} {439} (\bibinfo {year} {1989})}\BibitemShut {NoStop}%
\bibitem [{\citenamefont {Dai}\ \emph {et~al.}(2005)\citenamefont {Dai}, \citenamefont {Haule},\ and\ \citenamefont {Kotliar}}]{Dai2005}%
  \BibitemOpen
  \bibfield  {author} {\bibinfo {author} {\bibfnamefont {X.}~\bibnamefont {Dai}}, \bibinfo {author} {\bibfnamefont {K.}~\bibnamefont {Haule}},\ and\ \bibinfo {author} {\bibfnamefont {G.}~\bibnamefont {Kotliar}},\ }\bibfield  {journal} {\bibinfo  {journal} {Physical Review B}\ }\textbf {\bibinfo {volume} {72}},\ \href {https://doi.org/10.1103/physrevb.72.045111} {10.1103/physrevb.72.045111} (\bibinfo {year} {2005})\BibitemShut {NoStop}%
\bibitem [{\citenamefont {Kaye}\ \emph {et~al.}(2024{\natexlab{a}})\citenamefont {Kaye}, \citenamefont {Huang}, \citenamefont {Strand},\ and\ \citenamefont {Gole{\v{z}}}}]{Kaye2024}%
  \BibitemOpen
  \bibfield  {author} {\bibinfo {author} {\bibfnamefont {J.}~\bibnamefont {Kaye}}, \bibinfo {author} {\bibfnamefont {Z.}~\bibnamefont {Huang}}, \bibinfo {author} {\bibfnamefont {H.~U.~R.}\ \bibnamefont {Strand}},\ and\ \bibinfo {author} {\bibfnamefont {D.}~\bibnamefont {Gole{\v{z}}}},\ }\href {https://doi.org/10.1103/PhysRevX.14.031034} {\bibfield  {journal} {\bibinfo  {journal} {Phys. Rev. X}\ }\textbf {\bibinfo {volume} {14}},\ \bibinfo {pages} {031034} (\bibinfo {year} {2024}{\natexlab{a}})}\BibitemShut {NoStop}%
\bibitem [{\citenamefont {Huang}\ \emph {et~al.}(2025)\citenamefont {Huang}, \citenamefont {Gole{\v{z}}}, \citenamefont {Strand},\ and\ \citenamefont {Kaye}}]{Huang2025}%
  \BibitemOpen
  \bibfield  {author} {\bibinfo {author} {\bibfnamefont {Z.}~\bibnamefont {Huang}}, \bibinfo {author} {\bibfnamefont {D.}~\bibnamefont {Gole{\v{z}}}}, \bibinfo {author} {\bibfnamefont {H.~U.~R.}\ \bibnamefont {Strand}},\ and\ \bibinfo {author} {\bibfnamefont {J.}~\bibnamefont {Kaye}},\ }\href {https://doi.org/10.21468/SciPostPhys.19.5.121} {\bibfield  {journal} {\bibinfo  {journal} {SciPost Phys.}\ }\textbf {\bibinfo {volume} {19}},\ \bibinfo {pages} {121} (\bibinfo {year} {2025})}\BibitemShut {NoStop}%
\bibitem [{tri(2026)}]{triqs_xca}%
  \BibitemOpen
  \href {https://github.com/TRIQS/xca/releases/tag/0.1.0} {\bibinfo {title} {{TRIQS} arbitrary crossing approximation ({XCA}) impurity solver}} (\bibinfo {year} {2026}),\ \bibinfo {note} {version 0.1.0}\BibitemShut {NoStop}%
\bibitem [{\citenamefont {Huang}\ \emph {et~al.}(2026)\citenamefont {Huang}, \citenamefont {Yeh}, \citenamefont {Lin}, \citenamefont {Wentzell}, \citenamefont {Kaye},\ and\ \citenamefont {Strand}}]{Huang2026_adapol}%
  \BibitemOpen
  \bibfield  {author} {\bibinfo {author} {\bibfnamefont {Z.}~\bibnamefont {Huang}}, \bibinfo {author} {\bibfnamefont {C.-N.}\ \bibnamefont {Yeh}}, \bibinfo {author} {\bibfnamefont {L.}~\bibnamefont {Lin}}, \bibinfo {author} {\bibfnamefont {N.}~\bibnamefont {Wentzell}}, \bibinfo {author} {\bibfnamefont {J.}~\bibnamefont {Kaye}},\ and\ \bibinfo {author} {\bibfnamefont {H.~U.~R.}\ \bibnamefont {Strand}},\ }\href {https://arxiv.org/abs/2609.40150} {\bibinfo {title} {adapol: Adaptive pole-fitting for quantum many-body physics}} (\bibinfo {year} {2026}),\ \Eprint {https://arxiv.org/abs/2609.40150} {arXiv:2609.40150 [cond-mat.str-el]} \BibitemShut {NoStop}%
\bibitem [{\citenamefont {Kaye}\ \emph {et~al.}(2022)\citenamefont {Kaye}, \citenamefont {Chen},\ and\ \citenamefont {Parcollet}}]{kaye22_dlr}%
  \BibitemOpen
  \bibfield  {author} {\bibinfo {author} {\bibfnamefont {J.}~\bibnamefont {Kaye}}, \bibinfo {author} {\bibfnamefont {K.}~\bibnamefont {Chen}},\ and\ \bibinfo {author} {\bibfnamefont {O.}~\bibnamefont {Parcollet}},\ }\href {https://doi.org/10.1103/PhysRevB.105.235115} {\bibfield  {journal} {\bibinfo  {journal} {Phys. Rev. B}\ }\textbf {\bibinfo {volume} {105}},\ \bibinfo {pages} {235115} (\bibinfo {year} {2022})}\BibitemShut {NoStop}%
\bibitem [{\citenamefont {Kaye}\ \emph {et~al.}(2024{\natexlab{b}})\citenamefont {Kaye}, \citenamefont {Strand},\ and\ \citenamefont {Wentzell}}]{kaye24_cppdlr}%
  \BibitemOpen
  \bibfield  {author} {\bibinfo {author} {\bibfnamefont {J.}~\bibnamefont {Kaye}}, \bibinfo {author} {\bibfnamefont {H.~U.~R.}\ \bibnamefont {Strand}},\ and\ \bibinfo {author} {\bibfnamefont {N.}~\bibnamefont {Wentzell}},\ }\href {https://doi.org/10.21105/joss.06297} {\bibfield  {journal} {\bibinfo  {journal} {J. Open Source Softw.}\ }\textbf {\bibinfo {volume} {9}},\ \bibinfo {pages} {6297} (\bibinfo {year} {2024}{\natexlab{b}})}\BibitemShut {NoStop}%
\bibitem [{\citenamefont {Eckstein}(2024)}]{Eckstein2024}%
  \BibitemOpen
  \bibfield  {author} {\bibinfo {author} {\bibfnamefont {M.}~\bibnamefont {Eckstein}},\ }\href@noop {} {\bibinfo {title} {Solving quantum impurity models in the non-equilibrium steady state with tensor trains}} (\bibinfo {year} {2024}),\ \bibinfo {note} {arXiv:2410.19707},\ \Eprint {https://arxiv.org/abs/2410.19707} {arXiv:2410.19707 [cond-mat.str-el]} \BibitemShut {NoStop}%
\bibitem [{\citenamefont {Kim}\ and\ \citenamefont {Werner}(2025)}]{KimWerner2025}%
  \BibitemOpen
  \bibfield  {author} {\bibinfo {author} {\bibfnamefont {A.~J.}\ \bibnamefont {Kim}}\ and\ \bibinfo {author} {\bibfnamefont {P.}~\bibnamefont {Werner}},\ }\href {https://doi.org/10.1103/PhysRevB.111.125120} {\bibfield  {journal} {\bibinfo  {journal} {Phys. Rev. B}\ }\textbf {\bibinfo {volume} {111}},\ \bibinfo {pages} {125120} (\bibinfo {year} {2025})}\BibitemShut {NoStop}%
\bibitem [{\citenamefont {Geng}\ \emph {et~al.}(2025)\citenamefont {Geng}, \citenamefont {Kim},\ and\ \citenamefont {Werner}}]{Geng2025}%
  \BibitemOpen
  \bibfield  {author} {\bibinfo {author} {\bibfnamefont {L.}~\bibnamefont {Geng}}, \bibinfo {author} {\bibfnamefont {A.~J.}\ \bibnamefont {Kim}},\ and\ \bibinfo {author} {\bibfnamefont {P.}~\bibnamefont {Werner}},\ }\href {https://doi.org/10.1103/jjjl-v1pj} {\bibfield  {journal} {\bibinfo  {journal} {Phys. Rev. B}\ }\textbf {\bibinfo {volume} {112}},\ \bibinfo {pages} {245119} (\bibinfo {year} {2025})}\BibitemShut {NoStop}%
\bibitem [{\citenamefont {Kim}\ \emph {et~al.}(2026)\citenamefont {Kim}, \citenamefont {Geng}, \citenamefont {Werner},\ and\ \citenamefont {Kim}}]{Kim2026}%
  \BibitemOpen
  \bibfield  {author} {\bibinfo {author} {\bibfnamefont {K.}~\bibnamefont {Kim}}, \bibinfo {author} {\bibfnamefont {L.}~\bibnamefont {Geng}}, \bibinfo {author} {\bibfnamefont {P.}~\bibnamefont {Werner}},\ and\ \bibinfo {author} {\bibfnamefont {A.~J.}\ \bibnamefont {Kim}},\ }\href@noop {} {\bibinfo {title} {Quantics tensor cross interpolation for high-order strong-coupling expansions}} (\bibinfo {year} {2026}),\ \bibinfo {note} {arXiv:2608.23160},\ \Eprint {https://arxiv.org/abs/2608.23160} {arXiv:2608.23160 [cond-mat.str-el]} \BibitemShut {NoStop}%
\bibitem [{\citenamefont {Schindler}\ and\ \citenamefont {Eckstein}(2026)}]{Schindler2026}%
  \BibitemOpen
  \bibfield  {author} {\bibinfo {author} {\bibfnamefont {B.}~\bibnamefont {Schindler}}\ and\ \bibinfo {author} {\bibfnamefont {M.}~\bibnamefont {Eckstein}},\ }\href@noop {} {\bibinfo {title} {Accelerating a strong-coupling non-equilibrium steady-state impurity solver using (quantics) tensor trains}} (\bibinfo {year} {2026}),\ \bibinfo {note} {arXiv:2608.13146},\ \Eprint {https://arxiv.org/abs/2608.13146} {arXiv:2608.13146 [cond-mat.str-el]} \BibitemShut {NoStop}%
\bibitem [{\citenamefont {Kroha}\ and\ \citenamefont {W\"{o}lfle}(2005)}]{Kroha2005}%
  \BibitemOpen
  \bibfield  {author} {\bibinfo {author} {\bibfnamefont {J.}~\bibnamefont {Kroha}}\ and\ \bibinfo {author} {\bibfnamefont {P.}~\bibnamefont {W\"{o}lfle}},\ }\href {https://doi.org/10.1143/jpsj.74.16} {\bibfield  {journal} {\bibinfo  {journal} {Journal of the Physical Society of Japan}\ }\textbf {\bibinfo {volume} {74}},\ \bibinfo {pages} {16} (\bibinfo {year} {2005})}\BibitemShut {NoStop}%
\bibitem [{\citenamefont {Cox}\ and\ \citenamefont {Ruckenstein}(1993)}]{Cox1993}%
  \BibitemOpen
  \bibfield  {author} {\bibinfo {author} {\bibfnamefont {D.~L.}\ \bibnamefont {Cox}}\ and\ \bibinfo {author} {\bibfnamefont {A.~E.}\ \bibnamefont {Ruckenstein}},\ }\href {https://doi.org/10.1103/physrevlett.71.1613} {\bibfield  {journal} {\bibinfo  {journal} {Physical Review Letters}\ }\textbf {\bibinfo {volume} {71}},\ \bibinfo {pages} {1613} (\bibinfo {year} {1993})}\BibitemShut {NoStop}%
\bibitem [{\citenamefont {Sposetti}\ \emph {et~al.}(2016)\citenamefont {Sposetti}, \citenamefont {Manuel},\ and\ \citenamefont {Roura-Bas}}]{Sposetti2016}%
  \BibitemOpen
  \bibfield  {author} {\bibinfo {author} {\bibfnamefont {C.~N.}\ \bibnamefont {Sposetti}}, \bibinfo {author} {\bibfnamefont {L.~O.}\ \bibnamefont {Manuel}},\ and\ \bibinfo {author} {\bibfnamefont {P.}~\bibnamefont {Roura-Bas}},\ }\bibfield  {journal} {\bibinfo  {journal} {Physical Review B}\ }\textbf {\bibinfo {volume} {94}},\ \href {https://doi.org/10.1103/physrevb.94.085139} {10.1103/physrevb.94.085139} (\bibinfo {year} {2016})\BibitemShut {NoStop}%
\bibitem [{\citenamefont {Parcollet}\ and\ \citenamefont {Georges}(1997)}]{Parcollet1997}%
  \BibitemOpen
  \bibfield  {author} {\bibinfo {author} {\bibfnamefont {O.}~\bibnamefont {Parcollet}}\ and\ \bibinfo {author} {\bibfnamefont {A.}~\bibnamefont {Georges}},\ }\href {https://doi.org/10.1103/PhysRevLett.79.4665} {\bibfield  {journal} {\bibinfo  {journal} {Phys. Rev. Lett.}\ }\textbf {\bibinfo {volume} {79}},\ \bibinfo {pages} {4665} (\bibinfo {year} {1997})}\BibitemShut {NoStop}%
\bibitem [{\citenamefont {Parcollet}\ \emph {et~al.}(1998)\citenamefont {Parcollet}, \citenamefont {Georges}, \citenamefont {Kotliar},\ and\ \citenamefont {Sengupta}}]{Parcollet1998}%
  \BibitemOpen
  \bibfield  {author} {\bibinfo {author} {\bibfnamefont {O.}~\bibnamefont {Parcollet}}, \bibinfo {author} {\bibfnamefont {A.}~\bibnamefont {Georges}}, \bibinfo {author} {\bibfnamefont {G.}~\bibnamefont {Kotliar}},\ and\ \bibinfo {author} {\bibfnamefont {A.}~\bibnamefont {Sengupta}},\ }\href {https://doi.org/10.1103/PhysRevB.58.3794} {\bibfield  {journal} {\bibinfo  {journal} {Phys. Rev. B}\ }\textbf {\bibinfo {volume} {58}},\ \bibinfo {pages} {3794} (\bibinfo {year} {1998})}\BibitemShut {NoStop}%
\bibitem [{\citenamefont {Caffarel}\ and\ \citenamefont {Krauth}(1994)}]{CaffarelKrauth1994}%
  \BibitemOpen
  \bibfield  {author} {\bibinfo {author} {\bibfnamefont {M.}~\bibnamefont {Caffarel}}\ and\ \bibinfo {author} {\bibfnamefont {W.}~\bibnamefont {Krauth}},\ }\href {https://doi.org/10.1103/PhysRevLett.72.1545} {\bibfield  {journal} {\bibinfo  {journal} {Phys. Rev. Lett.}\ }\textbf {\bibinfo {volume} {72}},\ \bibinfo {pages} {1545} (\bibinfo {year} {1994})}\BibitemShut {NoStop}%
\bibitem [{\citenamefont {Weber}\ \emph {et~al.}(2012)\citenamefont {Weber}, \citenamefont {Amaricci}, \citenamefont {Capone},\ and\ \citenamefont {Littlewood}}]{WeberAmaricci2012}%
  \BibitemOpen
  \bibfield  {author} {\bibinfo {author} {\bibfnamefont {C.}~\bibnamefont {Weber}}, \bibinfo {author} {\bibfnamefont {A.}~\bibnamefont {Amaricci}}, \bibinfo {author} {\bibfnamefont {M.}~\bibnamefont {Capone}},\ and\ \bibinfo {author} {\bibfnamefont {P.~B.}\ \bibnamefont {Littlewood}},\ }\href {https://doi.org/10.1103/PhysRevB.86.115136} {\bibfield  {journal} {\bibinfo  {journal} {Phys. Rev. B}\ }\textbf {\bibinfo {volume} {86}},\ \bibinfo {pages} {115136} (\bibinfo {year} {2012})}\BibitemShut {NoStop}%
\bibitem [{\citenamefont {Bulla}\ \emph {et~al.}(2008)\citenamefont {Bulla}, \citenamefont {Costi},\ and\ \citenamefont {Pruschke}}]{Bulla2008}%
  \BibitemOpen
  \bibfield  {author} {\bibinfo {author} {\bibfnamefont {R.}~\bibnamefont {Bulla}}, \bibinfo {author} {\bibfnamefont {T.~A.}\ \bibnamefont {Costi}},\ and\ \bibinfo {author} {\bibfnamefont {T.}~\bibnamefont {Pruschke}},\ }\href {https://doi.org/10.1103/RevModPhys.80.395} {\bibfield  {journal} {\bibinfo  {journal} {Rev. Mod. Phys.}\ }\textbf {\bibinfo {volume} {80}},\ \bibinfo {pages} {395} (\bibinfo {year} {2008})}\BibitemShut {NoStop}%
\bibitem [{\citenamefont {{\v{Z}}itko}(2009)}]{Zitko2009}%
  \BibitemOpen
  \bibfield  {author} {\bibinfo {author} {\bibfnamefont {R.}~\bibnamefont {{\v{Z}}itko}},\ }\href {https://doi.org/10.1016/j.cpc.2009.02.007} {\bibfield  {journal} {\bibinfo  {journal} {Comput. Phys. Commun.}\ }\textbf {\bibinfo {volume} {180}},\ \bibinfo {pages} {1271} (\bibinfo {year} {2009})}\BibitemShut {NoStop}%
\bibitem [{\citenamefont {Gull}\ \emph {et~al.}(2011)\citenamefont {Gull}, \citenamefont {Millis}, \citenamefont {Lichtenstein}, \citenamefont {Rubtsov}, \citenamefont {Troyer},\ and\ \citenamefont {Werner}}]{Gull2011}%
  \BibitemOpen
  \bibfield  {author} {\bibinfo {author} {\bibfnamefont {E.}~\bibnamefont {Gull}}, \bibinfo {author} {\bibfnamefont {A.~J.}\ \bibnamefont {Millis}}, \bibinfo {author} {\bibfnamefont {A.~I.}\ \bibnamefont {Lichtenstein}}, \bibinfo {author} {\bibfnamefont {A.~N.}\ \bibnamefont {Rubtsov}}, \bibinfo {author} {\bibfnamefont {M.}~\bibnamefont {Troyer}},\ and\ \bibinfo {author} {\bibfnamefont {P.}~\bibnamefont {Werner}},\ }\href {https://doi.org/10.1103/RevModPhys.83.349} {\bibfield  {journal} {\bibinfo  {journal} {Rev. Mod. Phys.}\ }\textbf {\bibinfo {volume} {83}},\ \bibinfo {pages} {349} (\bibinfo {year} {2011})}\BibitemShut {NoStop}%
\bibitem [{\citenamefont {Gull}(2008)}]{triqs_ctqmc_gull}%
  \BibitemOpen
  \bibfield  {author} {\bibinfo {author} {\bibfnamefont {E.}~\bibnamefont {Gull}},\ }\emph {\bibinfo {title} {Continuous-time quantum Monte Carlo algorithms for fermions}},\ \href {https://doi.org/10.3929/ethz-a-005722583} {Ph.D. thesis},\ \bibinfo  {school} {ETH Zurich} (\bibinfo {year} {2008})\BibitemShut {NoStop}%
\bibitem [{\citenamefont {Boehnke}(2015)}]{lewin_thesis}%
  \BibitemOpen
  \bibfield  {author} {\bibinfo {author} {\bibfnamefont {L.~V.}\ \bibnamefont {Boehnke}},\ }\emph {\bibinfo {title} {Susceptibilities in materials with multiple strongly correlated orbitals}},\ \href {http://ediss.sub.uni-hamburg.de/volltexte/2015/7325/pdf/Dissertation.pdf} {Ph.D. thesis},\ \bibinfo  {school} {Universit\"{a}t Hamburg} (\bibinfo {year} {2015})\BibitemShut {NoStop}%
\bibitem [{\citenamefont {Rozenberg}\ \emph {et~al.}(1999)\citenamefont {Rozenberg}, \citenamefont {Chitra},\ and\ \citenamefont {Kotliar}}]{RozenbergChitraKotliar1999}%
  \BibitemOpen
  \bibfield  {author} {\bibinfo {author} {\bibfnamefont {M.~J.}\ \bibnamefont {Rozenberg}}, \bibinfo {author} {\bibfnamefont {R.}~\bibnamefont {Chitra}},\ and\ \bibinfo {author} {\bibfnamefont {G.}~\bibnamefont {Kotliar}},\ }\href {https://doi.org/10.1103/PhysRevLett.83.3498} {\bibfield  {journal} {\bibinfo  {journal} {Phys. Rev. Lett.}\ }\textbf {\bibinfo {volume} {83}},\ \bibinfo {pages} {3498} (\bibinfo {year} {1999})}\BibitemShut {NoStop}%
\bibitem [{\citenamefont {Bulla}\ \emph {et~al.}(2001)\citenamefont {Bulla}, \citenamefont {Costi},\ and\ \citenamefont {Vollhardt}}]{BullaCostiVollhardt2001}%
  \BibitemOpen
  \bibfield  {author} {\bibinfo {author} {\bibfnamefont {R.}~\bibnamefont {Bulla}}, \bibinfo {author} {\bibfnamefont {T.~A.}\ \bibnamefont {Costi}},\ and\ \bibinfo {author} {\bibfnamefont {D.}~\bibnamefont {Vollhardt}},\ }\href {https://doi.org/10.1103/PhysRevB.64.045103} {\bibfield  {journal} {\bibinfo  {journal} {Phys. Rev. B}\ }\textbf {\bibinfo {volume} {64}},\ \bibinfo {pages} {045103} (\bibinfo {year} {2001})}\BibitemShut {NoStop}%
\bibitem [{\citenamefont {Goldberger}\ \emph {et~al.}(2026)\citenamefont {Goldberger}, \citenamefont {Zemach}, \citenamefont {Zhang}, \citenamefont {Yu}, \citenamefont {Gull}, \citenamefont {Cohen},\ and\ \citenamefont {Erpenbeck}}]{Goldberger2026}%
  \BibitemOpen
  \bibfield  {author} {\bibinfo {author} {\bibfnamefont {D.}~\bibnamefont {Goldberger}}, \bibinfo {author} {\bibfnamefont {I.}~\bibnamefont {Zemach}}, \bibinfo {author} {\bibfnamefont {L.}~\bibnamefont {Zhang}}, \bibinfo {author} {\bibfnamefont {Y.}~\bibnamefont {Yu}}, \bibinfo {author} {\bibfnamefont {E.}~\bibnamefont {Gull}}, \bibinfo {author} {\bibfnamefont {G.}~\bibnamefont {Cohen}},\ and\ \bibinfo {author} {\bibfnamefont {A.}~\bibnamefont {Erpenbeck}},\ }\href {https://doi.org/10.48550/ARXIV.2605.02228} {\bibinfo {title} {Validity and limits of low order hybridization expansion approaches for multi-orbital systems}} (\bibinfo {year} {2026})\BibitemShut {NoStop}%
\bibitem [{\citenamefont {Rilloranza}\ \emph {et~al.}()\citenamefont {Rilloranza}, \citenamefont {Huang}, \citenamefont {Gole{\v{z}}}, \citenamefont {Strand},\ and\ \citenamefont {Kaye}}]{Rilloranza_inprep}%
  \BibitemOpen
  \bibfield  {author} {\bibinfo {author} {\bibfnamefont {P.}~\bibnamefont {Rilloranza}}, \bibinfo {author} {\bibfnamefont {Z.}~\bibnamefont {Huang}}, \bibinfo {author} {\bibfnamefont {D.}~\bibnamefont {Gole{\v{z}}}}, \bibinfo {author} {\bibfnamefont {H.~U.~R.}\ \bibnamefont {Strand}},\ and\ \bibinfo {author} {\bibfnamefont {J.}~\bibnamefont {Kaye}},\ }\bibinfo {note} {in preparation}\BibitemShut {NoStop}%
\bibitem [{\citenamefont {LaBollita}\ \emph {et~al.}(2025)\citenamefont {LaBollita}, \citenamefont {Kaye},\ and\ \citenamefont {Hampel}}]{labollita25}%
  \BibitemOpen
  \bibfield  {author} {\bibinfo {author} {\bibfnamefont {H.}~\bibnamefont {LaBollita}}, \bibinfo {author} {\bibfnamefont {J.}~\bibnamefont {Kaye}},\ and\ \bibinfo {author} {\bibfnamefont {A.}~\bibnamefont {Hampel}},\ }\href {https://doi.org/10.1103/PhysRevB.111.115155} {\bibfield  {journal} {\bibinfo  {journal} {Phys. Rev. B}\ }\textbf {\bibinfo {volume} {111}},\ \bibinfo {pages} {115155} (\bibinfo {year} {2025})}\BibitemShut {NoStop}%
\bibitem [{\citenamefont {R\"uegg}\ \emph {et~al.}(2013)\citenamefont {R\"uegg}, \citenamefont {Gull}, \citenamefont {Fiete},\ and\ \citenamefont {Millis}}]{Ruegg2013}%
  \BibitemOpen
  \bibfield  {author} {\bibinfo {author} {\bibfnamefont {A.}~\bibnamefont {R\"uegg}}, \bibinfo {author} {\bibfnamefont {E.}~\bibnamefont {Gull}}, \bibinfo {author} {\bibfnamefont {G.~A.}\ \bibnamefont {Fiete}},\ and\ \bibinfo {author} {\bibfnamefont {A.~J.}\ \bibnamefont {Millis}},\ }\href {https://doi.org/10.1103/PhysRevB.87.075124} {\bibfield  {journal} {\bibinfo  {journal} {Phys. Rev. B}\ }\textbf {\bibinfo {volume} {87}},\ \bibinfo {pages} {075124} (\bibinfo {year} {2013})}\BibitemShut {NoStop}%
\end{thebibliography}
\end{document}